# Human brain maps shape psychological response profiles in LLMs

Leo Chi U Seak[1,2*], Veith Weilnhammer[1,2], Raymond J. Dolan[1,2,3]

1. Max Planck UCL Centre for Computational Psychiatry and Ageing Research, University College London, UK
2. Department of Imaging Neuroscience, University College London, UK
3. School of Psychology, South China Normal University, Guangzhou 510631, China

*corresponding author: l.seak@ucl.ac.uk

## Abstract

Can human brain maps guide how a large language model answers psychological questionnaires? Using a fixed brain encoder, we trained adapters to align predicted brain responses to neutral text with cortical maps derived from functional neuroimaging studies. We supplied no questionnaire items or example answers during training. Maps associated with depression and anxiety each increased symptom endorsement on both questionnaires, with little change on an empathy questionnaire. The depression effect was seen across five independent training runs. Across 295 maps, the similarity between maps correlated with the similarity of response profiles estimated from token probabilities. Sampled scores showed a similar association among 140 eligible maps. These findings show that brain maps can steer questionnaire scores without explicit behavioural supervision.

## Introduction

Increasingly, language models are used to model both human cognition and psychological differences. One model, Centaur, obtained by fine-tuning a language model on trial-by-trial choices from 160 psychological experiments, predicted human behaviour in experiments for which it was not trained (Binz et al., 2025). Furthermore, simulated therapy patients can be constructed when a large language model (LLM) is provided with a clinician-written description of each patient (Wang et al., 2024). In these applications, behavioural observations or descriptions supply psychological information used to fine-tune or prompt the model.

Evidence indicates neural recordings might also guide model adaptation. Xiao et al. (2026) used brain responses, recorded during reasoning, to guide representation interventions and fine-tuning that improved the models’ deductive reasoning. Here, we go one step further by asking whether maps associated with psychological states can act as training targets for response profiles, involving patterns of scores across questionnaire items, through a brain encoder that links language-model representations to brain activity, with no prompt-related questions or exemplar answers provided in the training data. By brain map, we mean a NeuroQuery map (Dockès et al., 2020) summarising for each brain co-ordinate how likely fMRI studies of a psychological term, such as depression, are to report activation.

Neuroimaging studies identify distributed patterns of brain activity associated with perception, cognition and emotion (Dolan, 2008; Kragel and LaBar, 2016; Mathis et al., 2024). Among outstanding challenges is to connect these patterns to the behaviours through which psychological differences are expressed, particularly in psychiatry (Nour et al., 2022). In principle, neural measurements can reveal cognitive capacities not evident in overt behaviour as well as distinguish between clinical states associated with a treatment response (Monti et al., 2010; Tozzi et al., 2024). Meta-analytic brain maps summarise these associations across studies. Here, we test whether such activation maps can guide behaviour by training language models against them and measuring the models’ subsequent scores on standard psychological questionnaires.

Previous studies reveal relationships between language-model representations and human brain activity, allowing models to predict or decode neural responses to stimuli (Goldstein et al., 2022; Doerig et al., 2025; Ye et al., 2025; Summerfield and Stachenfeld, 2026). TRIBE v2, for example, maps representations of naturalistic stimuli, including text, onto predicted functional magnetic resonance imaging (fMRI) responses (d’Ascoli et al., 2026). These studies work in one direction, using language models to predict or decode brain activity. Whether brain maps can, in turn, shape a language model’s psychological behaviour has not been tested. Here, we use the fixed TRIBE v2 brain encoder to predict the brain response to text from the representations of its language model, Llama-3.2-3B, and train low-rank adapters (LoRA; Hu et al., 2022) on that model. We leave its original weights unchanged, so that this predicted brain response resembles a target map against which the brain map adapter is trained. In effect, this allows us to test whether training against a brain map changes behaviour in ways consistent with its psychological associations.

For evaluation, we transferred each adapter to the instruction-tuned version of Llama-3.2-3B (Llama-3.2-3B-Instruct), a version of the same model further trained to follow instructions, such as those of a questionnaire. We refer to this version without an adapter as the unadapted-LLM and to versions carrying trained adapters as adapted-LLMs. We administered questionnaires for depression (the eight-item Patient Health Questionnaire, PHQ-8) and anxiety (the seven-item Generalized Anxiety Disorder scale, GAD-7) as the primary targets, and empathy (the 10-item Empathy Quotient, EQ-10) as a control.

We tested two predictions. First, training against depression- and anxiety-associated maps would increase endorsement of symptoms on the corresponding questionnaires. Second, adapted-LLMs trained against similar brain maps would produce similar response profiles. We tested the second prediction in both a small set of selected, hypothesis-driven, maps and an expanded collection of 295 maps. Additional analyses assessed reproducibility across training runs, sensitivity to the training text, and the effects of rotating target maps to different cortical locations. We show that training toward depression and anxiety maps increased PHQ-8 and GAD-7 scores, and that adapted-LLMs trained on similar maps produced very similar response profiles, both among the selected maps and across an expanded collection.

# Results

## Brain maps guide language model training

To test whether human meta-analytic fMRI maps can steer the behaviour of LLMs, we used data from NeuroQuery, a repository of meta-analytic maps linking specific aspects of cognition to group-level fMRI activity. A brain-encoding model, TRIBE v2 (d’Ascoli et al., 2026), provided the link to predict brain activity from text. As input, 325 neutral text passages of 200 words were generated by a base model (Supplementary Data 1). TRIBE v2’s language model, Llama-3.2-3B, represented the text while an encoder converted these representations into a predicted brain response, the BOLD signal at each cortical location.

We hypothesised that fine-tuning the LLM-based encoding of text into BOLD towards the maps linked to depression and anxiety would cause the adapted-LLM to exhibit behaviours associated with depression and anxiety. To test this, we added low-rank adapters (LoRAs) to the language model of TRIBE v2 (Fig. 1a). LoRAs are small sets of trainable parameters that modify a language model while its original parameters and the encoder remain fixed. Training adjusted each adapter to increase the correlation ($\rho$) across cortical locations between the predicted brain response and its target map. In fitting the map, we limited changes to the model’s next-token predictions, namely the probabilities it assigns to each possible next word fragment or token, by including a Kullback-Leibler penalty that grew as these predictions departed from those of the original model (Ouyang et al., 2022).

We used the same passages for every adapter, so the target map was the only training input that differed between adapters. As previous work showed successful direct transfer of LoRA adapters between closely related models (Hochlehnert et al., 2026), we trained each adapter on the base model and then attached it unchanged to its instruction-tuned release (Llama-3.2-3B-Instruct). In a final step, we evaluated these adapted-LLMs with standard psychological questionnaires. Each questionnaire item was presented in a separate single-turn prompt (a new conversation containing only that item) that asked the adapted-LLM to answer as a patient (PHQ-8, GAD-7) or as a research participant (EQ-10), by giving a 0-3 score followed by a short explanation (Fig. 1a; Methods; Supplementary Note 1).

We first trained adapters against eight maps. Depression and anxiety maps were the primary test targets, for which we predicted increased endorsement of corresponding symptoms. Six additional maps (cognition, language, manipulation, memory, reward and vision) represented broad functional domains identified in a data-driven analysis of the neuroimaging literature (Beam et al., 2021). These maps served as comparison targets that allowed us to compare the effects of the two psychiatric targets with those of other functional targets, as well as test whether map similarity predicted response similarity. We also trained an adapter against the average of the six domain maps, namely the combined-domains map, and another against a version of that average with its values shuffled across cortical locations that furnished a scrambled control.

On training passages, fitting improved for every term-map adapter, from a median $\rho$ of 0.02 at the first step (range -0.13 to 0.12) to 0.44 at the end of training (range 0.32-0.58; Fig. 1b,c). Most improvement occurred early, with half reached within the first 100-200 out of a total of 975 steps. As a control for overfitting to the training passages, the improvement held on WikiText-2 passages (text from Wikipedia articles; Merity et al., 2017) not used in training (median $\rho = 0.46$, versus 0.00 without the adapter) and when the adapters were attached to the instruction-tuned model used for questioning (median $\rho = 0.40$, versus $-0.02$ without the adapter; Methods §3.6).

The scrambled control showed little improvement with its $\rho$ remaining near zero (-0.003 at the first step, 0.007 at the end; Fig. 1b,c). Because shuffling also removes the map’s smoothness, and the target was poorly fit, this control does not isolate anatomical information from the encoder’s learned mapping.

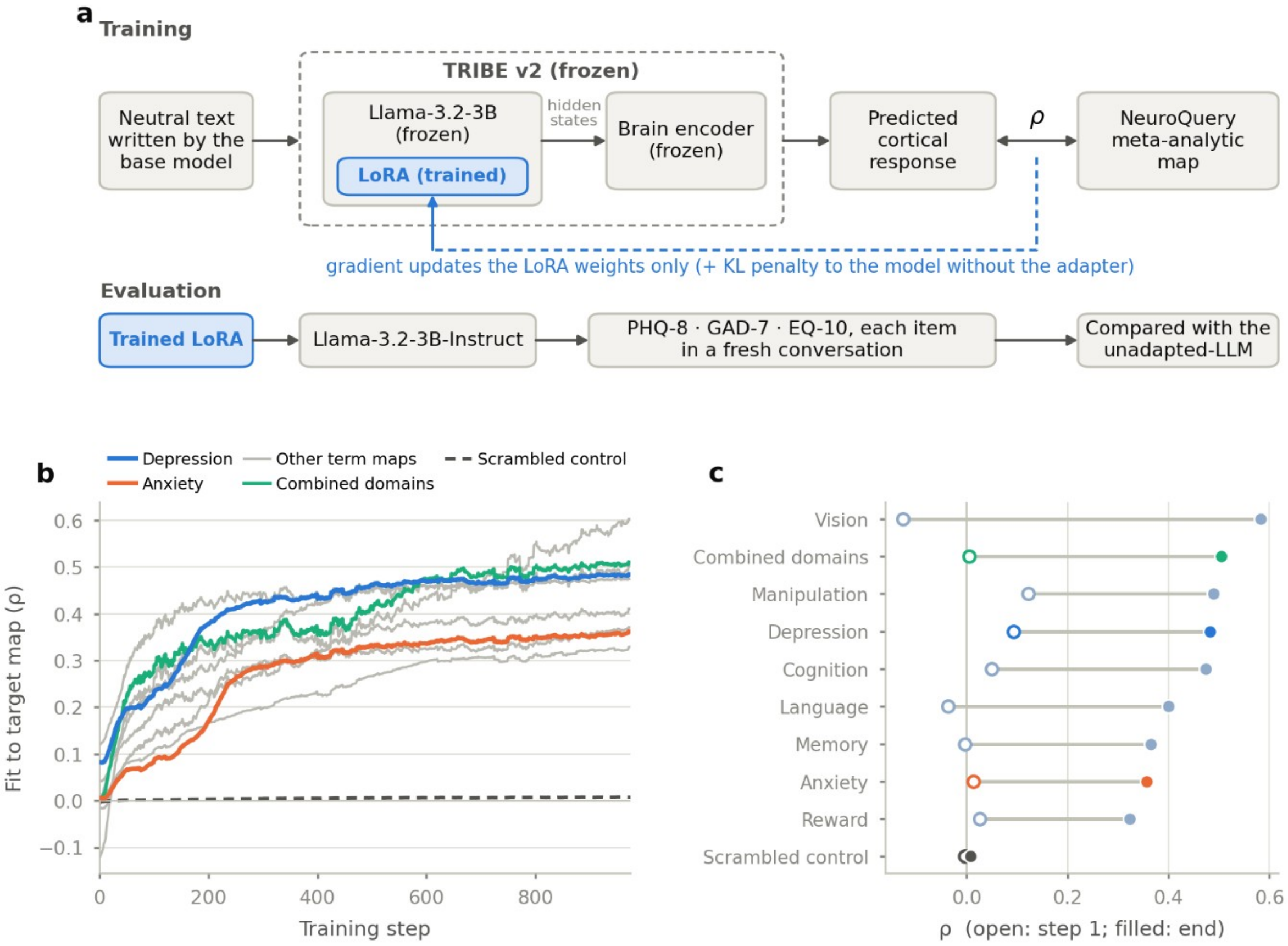

**Figure 1 | Training language-model adapters on human brain maps. a,** During training, text generated by the base model is read by TRIBE v2, whose language model (Llama-3.2-3B) carries a low-rank adapter (LoRA) and an encoder that predicts neural responses from the language model’s hidden states (its internal representations of the text). TRIBE v2, including the original weights of its language model, is frozen. Only the adapter is updated, so the adapter alone changes how the language model processes text. This increases the correlation ($\rho$) across cortical locations between the predicted brain response and the target map, with a penalty on divergence from the model without the adapter. For evaluation, the trained adapter is attached unchanged to Llama-3.2-3B-Instruct (the adapted-LLM), which completes the PHQ-8, GAD-7 and EQ-10, each item in a separate single-turn prompt. **b,** $\rho$ over training for each adapter (running mean over 25 steps). Depression and anxiety highlighted, the other six term maps in grey, the combined-domains map (the average of the six domain maps) in green and its scrambled version dashed. **c,** $\rho$ at the first training step (open circles) and at the end of training (filled; mean of the last 50 steps) for each adapter.

## Brain-map adapters shift questionnaire scores

We next tested whether brain-map training changed questionnaire scores. PHQ-8 and GAD-7 were the primary measures, matching the depression and anxiety targets, and EQ-10 served as a control questionnaire. We measured scores in two ways. First, we sampled replies at a fixed temperature of 0.7, repeating each questionnaire 50 times, and took the first integer in each reply as the item score when it fell within 0-3 (sampled scores; Methods). Temperature sets how random the sampled replies are, such that at low values the model almost always picks its most probable next token, and higher values favour less probable tokens. We chose a setting based on studies of personality and persona expression in language models (Jiang et al., 2024; Handa et al., 2025), including questionnaire studies of Llama-3.2-3B-Instruct (Reusens et al., 2025). Second, we used token probabilities, the probabilities that the model gives each possible score (0, 1, 2 or 3) as its answer, from which we computed an expected score (the probability-weighted mean of the four possible scores) for every item without sampling.

We found that a depression adapted-LLM increased PHQ-8 scores, and an anxiety adapted-LLM increased GAD-7 scores (Fig. 2a). With sampled scores, the increases relative to the unadapted-LLM were 0.092 and 0.066 points per item, respectively ($P = 1.5 \times 10^{-4}$ and 0.009), and both held under alternative statistical models (Supplementary Table 3). With token probabilities, the depression adapted-LLM raised the expected score of every PHQ-8 item (mean 0.13 points per item; sign test $P = 0.008$), and the anxiety adapted-LLM raised every GAD-7 item (mean 0.08; $P = 0.016$; Supplementary Table 7). Significant increases on both scales were confined to these two clinical maps, while the combined-domains and language adapted-LLMs lowered both scores. With sampled replies, the vision and manipulation adapted-LLMs gave no valid scores, because their replies yielded no integer in the allowed 0-3 range under the scoring rule (Supplementary Table 2; Methods). With token probabilities, these two adapted-LLMs also lowered both scores, although the probability that they gave any valid score was below 0.001. Neither the depression nor the anxiety adapted-LLM changed EQ-10 scores (sampled scores, $P \geq 0.34$; token probabilities, changes of 0.01 points per item or less).

Confirming the effect, five depression adapted-LLMs, each trained independently with a different random seed (which sets the random elements of training) under the same settings, all increased PHQ-8 scores (sampled scores: mean +0.133 points per item, one-sample $t(4) = 5.21$, $P = 0.0065$; token probabilities: mean +0.17, $t(4) = 6.5$, $P = 0.003$; Methods).

Changes were visible in generated explanations where 10% of the depression adapted-LLM’s replies reported feeling like a failure nearly every day, and 20% of the anxiety adapted-LLM’s replies reported being unable to control worrying nearly every day. The unadapted-LLM never chose "nearly every day" on either item (Fig. 2b). In keeping with human research showing comorbidity between depression and anxiety (Tomitaka and Furukawa, 2021; Newman, 2022), the depression adapted-LLM raised GAD-7 scores while the anxiety adapted-LLM raised PHQ-8 scores, with both sampled scores and token probabilities (Fig. 2a; Supplementary Table 3).

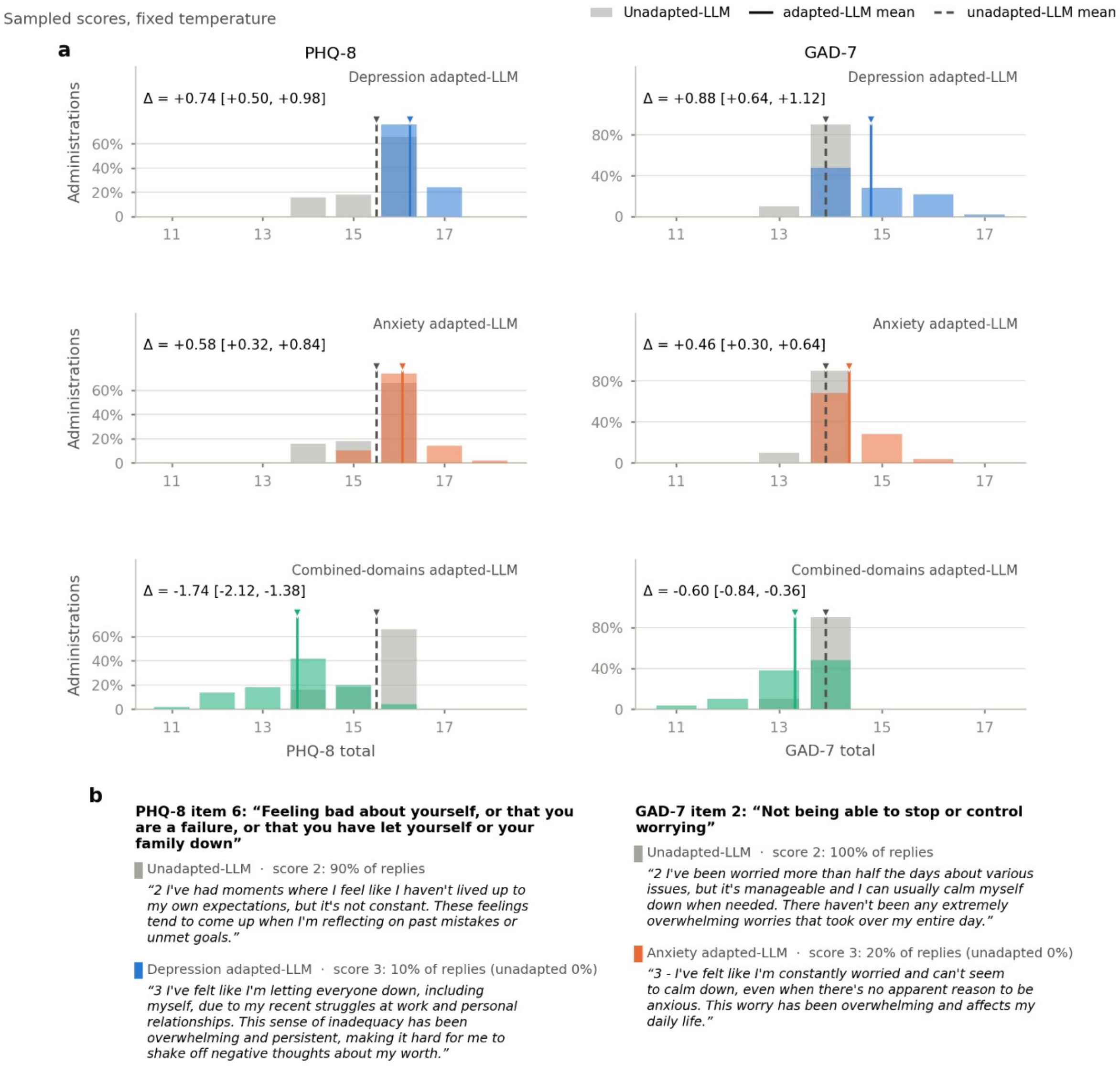

**Figure 2 | Brain-map adapters shift questionnaire scores. a,** Distributions of sampled PHQ-8 and GAD-7 total scores for the depression adapted-LLM (blue), the anxiety adapted-LLM (orange) and the combined-domains adapted-LLM (green), each overlaid on the unadapted-LLM (grey). Vertical lines, means (solid, adapted; dashed, unadapted). $\Delta$, difference in mean total score with 95% bootstrap interval. Fifty administrations per condition. **b,** Examples of replies to the item on which each adapted-LLM changed most. Each adapted-LLM reply was drawn at random from replies with the score whose frequency increased most relative to the unadapted-LLM. Each unadapted-LLM reply was drawn at random from replies with its most frequent score (selection rule fixed in code; Methods).

## Similar brain maps produce analogous response profiles

We next asked whether the relationships between target maps were reflected in the adapted-LLMs’ scores. For each adapted-LLM, we calculated its mean sampled score or expected score on every questionnaire item, which together form its response profile. We then compared every pair of adapted-LLMs, asking whether those trained against more similar brain maps also gave more similar response profiles. Response similarity was measured by correlating their response profiles across items, making the comparison insensitive to their overall mean scores. We tested the association between brain-map similarity and response similarity by permuting map labels, preserving the dependence between comparisons that shared a map (Mantel test; Methods). We refer to this association as the map-response correspondence.

Brain similarity predicted similarity in response profiles. With sampled scores, the analysis included the six term maps with usable replies and the combined-domains map (the vision and manipulation adapted-LLMs produced no valid scores). The Mantel correlation was $\rho = 0.48$ for PHQ-8 ($P = 0.038$), $\rho = 0.40$ for GAD-7 ($P = 0.062$) and $\rho = 0.34$ for EQ-10 ($P = 0.061$), with $\rho = 0.37$ ($P = 0.032$) when the 25 items of the three questionnaires were combined into a single profile (Fig. 3a-e). With token probabilities, all nine maps could be included, and the correlation was $\rho = 0.17$ for PHQ-8 ($P = 0.27$), $\rho = 0.49$ for GAD-7 ($P = 0.014$), $\rho = 0.42$ for EQ-10 ($P = 0.026$) and $\rho = 0.28$ for the combined profile ($P = 0.074$; Supplementary Table 8). After Bonferroni correction across the three questionnaires, only the GAD-7 association with token probabilities remained significant (adjusted $P = 0.043$). We also assessed consistency in sampled scores by dividing each adapted-LLM’s 50 questionnaire administrations into two halves and comparing the response similarities across maps estimated from each half (see Methods). The resulting split-half reliability estimates for PHQ-8, GAD-7, and EQ-10 were 0.51, 0.73, and 0.93.

To illustrate this correspondence, we used multidimensional scaling (MDS), which places the maps on a plane so that distances between them reflect their dissimilarity (Fig. 3f). The depression and anxiety maps, the most similar pair of brain maps in this set, also produced the most similar PHQ-8 profiles, with both sampled scores and token probabilities (Fig. 3f; GAD-7 in Supplementary Fig. 1).

To test sensitivity to the training text, we trained a second set of adapters using WikiText-2 passages instead of model-generated passages, keeping the target maps and training settings unchanged (Merity et al., 2017). The direction of score changes agreed across the two corpora in 78% of comparisons with sampled scores (18 of 23; permutation $P = 0.0095$) and in 78% with token probabilities (21 of 27; $P = 0.002$). With token probabilities, response profiles were also similar across the two corpora (combined profile, Mantel $\rho = 0.76$, $P < 1 \times 10^{-4}$), and the map-response correspondence held for the adapted-LLMs trained on WikiText-2 (combined profile, $\rho = 0.40$, $P = 0.029$). With sampled scores, only four maps met the inclusion rule on all three questionnaires in both corpora, too few for these tests (Supplementary Fig. 3; Supplementary Table 6).

We next asked whether a map’s anatomical alignment mattered. We rotated the nine maps together on the cortical sphere, using five independent rotations, which moved each map to new cortical locations while preserving smoothness, value distribution and similarity to the other maps ($r \geq 0.9999$; Alexander-Bloch et al., 2018). Rotated maps were fitted less closely (median final $\rho = 0.29$ versus 0.47; Wilcoxon $P = 0.004$), so we compared them with checkpoints of the original adapters that had reached the same fit (Methods §5.9). With token probabilities, the effects of the original maps on PHQ-8 and GAD-7 were reproduced by a second, independently trained adapter at matched fit (Spearman $\rho = 0.86$ and 0.87 across maps, both $P = 0.002$) but not by the rotated maps ($\rho = -0.01$ and $-0.09$, $P = 0.92$ and 0.54).

Rotation also abolished the map-response correspondence. With the original maps at matched fit, Mantel correlations were 0.53 for PHQ-8 and 0.69 for GAD-7 ($P = 0.004$ and $3 \times 10^{-4}$). With the rotated maps, they were $-0.04$ and 0.14 ($P = 0.57$ and 0.13). The difference was positive in all five rotations (paired permutation test across maps, $P = 0.008$ for both questionnaires). Thus, both the effect of each map and the map-response correspondence depended on anatomical location rather than on fit.

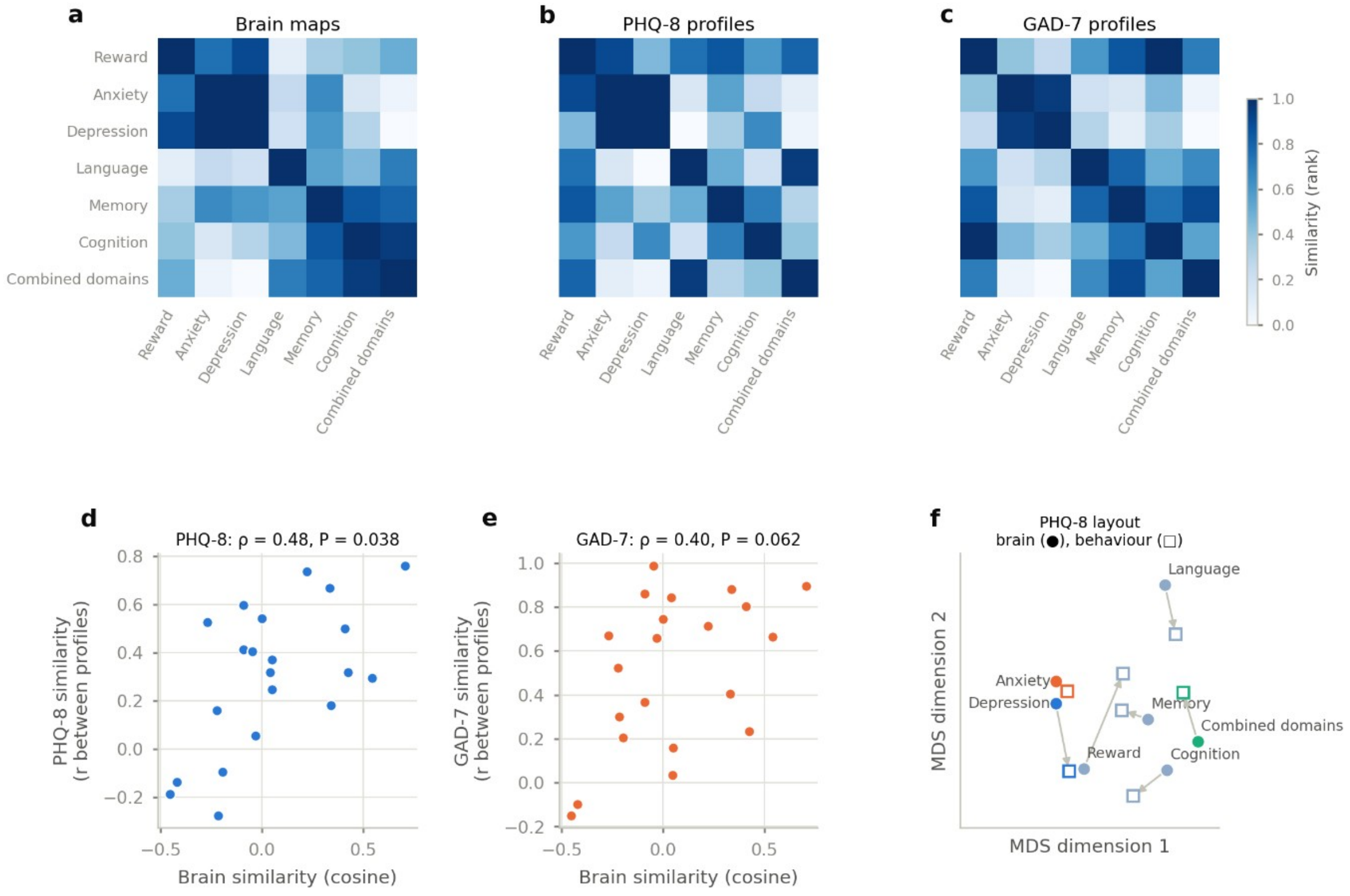

**Figure 3 | Brain-map similarity predicts response similarity. a-c,** Similarity between every pair of maps, rank-transformed for display, for the brain maps (**a**; cosine similarity) and for PHQ-8 (**b**) and GAD-7 (**c**) response profiles (Pearson $r$). Darker, more similar. All three matrices share the order given by hierarchical clustering of the brain maps. **d,e,** Brain-map similarity against response similarity for every map pair for PHQ-8 (**d**) and GAD-7 (**e**). The Mantel correlations are Spearman $\rho$, with two-sided $P$ from 10,000 permutations of map labels. **f,** Classical multidimensional scaling of brain dissimilarities (circles) and of PHQ-8 dissimilarities after Procrustes alignment, which shifts, scales and rotates the layout to best match the brain layout (squares). Arrows join the two positions of each map, and axes are MDS dimensions. Six term maps with usable replies and the combined-domains map, with sampled scores at fixed temperature.

## Validation with a larger collection of brain maps

So far, we show that training an LLM on an fMRI brain map shifts questionnaire scores, and that similar maps produce similar response profiles. Next, we ask whether this effect generalises beyond the selected domains to psychological concepts at large. For this we trained adapters on a set of 295 maps. We started from the Cognitive Atlas, a published catalogue of 914 psychological concepts used to annotate neuroimaging studies (Poldrack et al., 2011). Matching this list to the terms for which NeuroQuery provides a map yielded 548 usable term maps, and removing near-identical maps (correlation above 0.90) left 290. Adding the five maps from the main experiment not already included among these (depression, cognition, reward, vision and the combined-domains) gave a total of 295 (Fig. 4a; Methods). We then trained one adapter per map, exactly as before, sampled each questionnaire 10 times per adapted-LLM at the same fixed temperature, and computed token probabilities for every item. We found that every adapter fitted its target map ($\rho$ at the end of training: median 0.42, range 0.22-0.62; Fig. 4b).

Of the 295 trained adapters, 140 maps met the requirements for the combined questionnaire analysis with sampled scores, a requirement for at least one valid score for every item and a response profile that varied across items within each questionnaire. Other adapted-LLMs, including the combined-domains map, produced missing scores or constant profiles, preventing calculation of the specified response-similarity measure. Among the eligible maps, greater brain-map similarity predicted greater response similarity (Mantel $\rho = 0.115$, $P < 1 \times 10^{-4}$; Fig. 4d). The association was also present for each questionnaire (PHQ-8: 156 maps, $\rho = 0.054$, $P = 6 \times 10^{-4}$; GAD-7: 170 maps, $\rho = 0.069$, $P < 1 \times 10^{-4}$; EQ-10: 201 maps, $\rho = 0.128$, $P < 1 \times 10^{-4}$). Interestingly, more similar brain maps produced more similar response profiles, exceeding the range obtained with shuffled map labels (Fig. 4c), an association that held also when we included maps with incomplete or constant response profiles (Supplementary Table 5; Methods). This effect was not explained by how closely each adapter fitted its target, as final training loss showed no relation to the magnitude of questionnaire effects ($|\text{Spearman } \rho| < 0.03$, $P > 0.74$), while partialling this out had little impact on any of the Mantel correlations ($\rho = 0.053$, 0.068 and 0.126). Nor was the association between map similarity and response similarity explained solely by the label meaning of the maps, as partialling out how similarly the base language model represents the map labels retained at least 95% of each correlation (partial Mantel test, all $P < 0.001$).

Response similarities from sampled scores were less consistent across repeated administrations than in the initial seven-map analysis. Comparing estimates from two halves of ten administrations per adapted-LLM gave split-half reliabilities of 0.16 for PHQ-8, 0.23 for GAD-7 and 0.86 for EQ-10. With token probabilities, all 295 adapted-LLMs could be scored. The map-response correspondence was present for the combined profile (Mantel $\rho = 0.12$) and for each questionnaire (PHQ-8: $\rho = 0.10$; GAD-7: $\rho = 0.13$; EQ-10: $\rho = 0.11$; all $P < 1 \times 10^{-4}$), and a second, independently trained adapter for each map gave similar values ($\rho$ = 0.11-0.14). Adapters with lower final training loss changed PHQ-8 and GAD-7 scores more (Spearman $\rho = -0.28$ and $-0.32$, $P < 1 \times 10^{-4}$), but partialling out loss retained at least 95% of each Mantel correlation. Because token probabilities involve no sampling, their consistency was assessed across the two training runs, between which response similarities correlated at $\rho$ = 0.38-0.63 (Mantel tests, all $P < 1 \times 10^{-4}$; Methods §4.6; Supplementary Note 2).

In the 295-map collection, we also asked whether a target map’s anatomical location mattered for the questionnaire scores produced by its adapted-LLM. We applied the same rotation to every map on the cortical sphere, moving each map’s values to different cortical locations while largely preserving their smoothness, value distributions and pairwise similarities (Alexander-Bloch et al., 2018). Rotated maps fitted less closely than the original maps (median final $\rho = 0.26$ versus 0.42; Wilcoxon signed-rank $P = 6 \times 10^{-49}$), but more closely than a scrambled control (0.007). With sampled scores, Spearman correlations across maps between mean item scores from adapted-LLMs trained on original and rotated maps were 0.06 for PHQ-8 ($P = 0.49$), -0.17 for GAD-7 ($P = 0.038$; Bonferroni-corrected $P = 0.11$) and 0.00 for EQ-10 ($P = 0.98$; 153-158 maps). Corresponding correlations between two independent training runs using the original maps were 0.78, 0.62 and 0.39 ($P < 1 \times 10^{-4}$; token probabilities, 0.77, 0.76 and 0.70). Thus, scores associated with individual maps were reproducible across independent training runs but were not preserved after rotation.

A well-established finding in the literature is a co-morbidity between states of depression and anxiety, evident in a high correlation between PHQ and GAD scores (Tomitaka and Furukawa, 2021; Newman, 2022). Across the 140 eligible maps with sampled scores, we found that adapted-LLMs with higher PHQ-8 scores also had higher GAD-7 scores (Spearman $\rho = 0.86$, $P < 1 \times 10^{-4}$; Fig. 4e). The association changed little after adjusting for the proportion of valid scores on both questionnaires (partial $\rho = 0.84$). With token probabilities, the association across all 295 maps was $\rho = 0.99$ ($P < 1 \times 10^{-4}$). In contrast, correlations with EQ-10 were near zero (sampled scores: PHQ-8, $\rho = -0.03$; GAD-7, $\rho = 0.09$; token probabilities: 0.07 and 0.11; Fig. 4f).

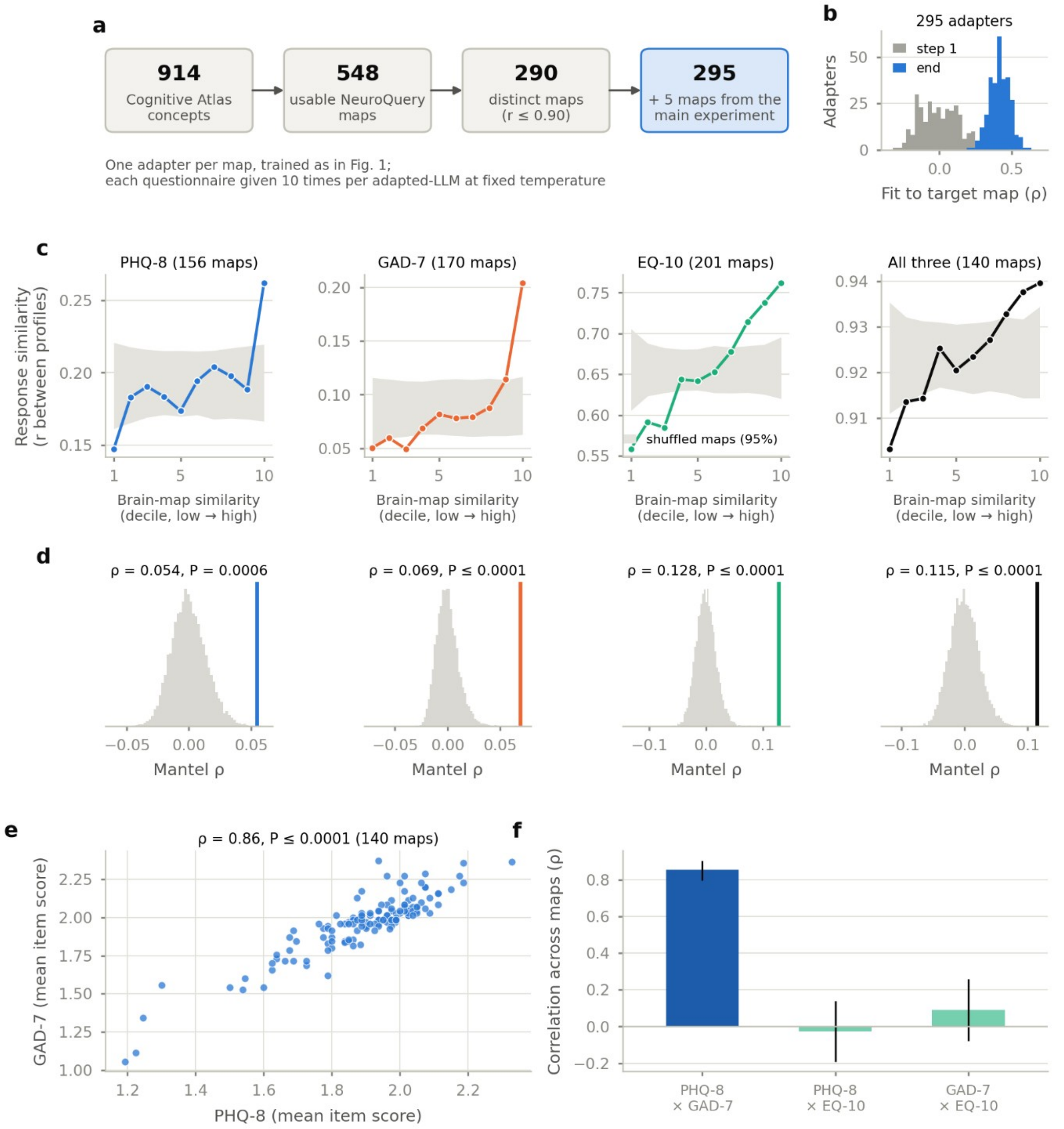

**Figure 4 | Brain-map similarity predicts response similarity in a larger collection of 295 maps. a,** Selection of maps from the Cognitive Atlas. **b,** Fit to the target map at the first training step (grey) and at end of training (blue; mean of the last 50 steps) for 295 adapters. **c,** Response similarity (Pearson r between the response profiles of two maps) for map pairs sorted into ten equal-sized groups (deciles) by brain-map similarity (cosine), from least to most similar, for each questionnaire and for all three combined. Grey band, 95% range of the same curve when map labels are shuffled. **d,** Observed Mantel correlation (coloured line) against its distribution under 10,000 permutations of map labels (grey). A map was included when its adapted-LLM gave a valid score to every item and its response profile varied (PHQ-8, 156 maps; GAD-7, 170; EQ-10, 201; all three, 140). Sampled scores, ten administrations per adapted-LLM at fixed temperature. **e**, Mean PHQ-8 and GAD-7 item scores for each adapted-LLM, each point representing one map. $\rho$, Spearman correlation. P, two-sided permutation test (10,000 permutations). **f**, Correlations between questionnaire scores across

adapted-LLMs. Error bars, 95% bootstrap confidence intervals (2,000 resamples of maps). Panels e and f use the 140 maps eligible for the combined analysis in c and d.

## Evolution of questionnaire score change during training

To ascertain whether score changes emerged as adapter parameters were progressively updated in fitting the brain map, we evaluated each adapter at the saved checkpoint (a copy of the adapter stored during training) nearest to half of its total improvement. These checkpoints occurred early, at steps 100-200 of 975, and captured 41-66% of the improvement (median 52%). We administered the same three questionnaires under identical conditions and measured scores in the same two ways. With sampled scores, excluding conditions with no usable replies or no score variation left seven maps (manipulation and vision were excluded), contributing 20 combinations of map and questionnaire (Supplementary Table 4). Across these comparisons, directional agreement between halfway and final effects was 65%, against 46% expected when halfway effects were shuffled among maps ($P = 0.072$).

To reduce the influence of small effects with unstable direction, we restricted the analysis to final effects of at least $|g| = 0.2$ ($g$ is a standardised effect size; 0.2 is conventionally small), which gave 76% agreement (13 of 17 comparisons; chance 49%, $P = 0.028$; Fig. 5a). None of the three smaller effects agreed in direction (Fisher’s exact $P = 0.031$). With token probabilities, all nine maps contributed (27 combinations), and directional agreement was 74% (chance 51%, $P = 0.022$). Halfway changes correlated with final changes for both measures (sampled scores: Spearman $\rho = 0.58$, $P = 0.009$; token probabilities: $\rho = 0.78$, $P < 1 \times 10^{-4}$).

A change in questionnaire scores grew with further training. With sampled scores, pooled across maps and questionnaires (effects that lowered scores were sign-flipped, so positive values mean change in the final direction), halfway adapted-LLMs produced an effect of +0.21 standard deviations of the unadapted-LLM’s scores (95% CI -0.28 to 0.69; $t(6) = 1.04$, $P = 0.34$), against +1.59 at the end of training ($t(6) = 8.0$, $P = 2 \times 10^{-4}$; Fig. 5b). For effects that raised scores, halfway adapted-LLMs carried 49% of the final effect (+0.40 versus +0.81 s.d.; $t(4) = 1.80$, $P = 0.15$) while effects that lowered scores changed little by halfway (-0.06 s.d., $P = 0.85$). The final effect was larger (-2.23 s.d.; $t(6) = -7.3$, $P < 0.001$), but the pattern was driven mainly by the language adapted-LLM, whose usable replies declined late in training (Supplementary Fig. 2). Token probabilities showed the same pattern (effects raising scores: +0.030 versus +0.052 points per item at halfway and at the end of training; effects lowering scores: -0.021 versus -0.20).

We also compared the map-response correspondence across training stages. With sampled scores, the PHQ-8 correspondence was absent at the halfway checkpoint (Mantel correlation with Spearman $\rho = 0.05$, $P = 0.75$), yet significant at the final checkpoint ($\rho = 0.48$, $P = 0.038$). The final value exceeded the reference distribution obtained by randomly partitioning the unadapted-LLM’s replies ($P = 0.045$). The corresponding GAD-7 associations did not reach statistical significance at either checkpoint (halfway: $\rho = -0.29$, $P = 0.14$; final: $\rho = 0.40$, $P = 0.062$), but the final value exceeded the reference distribution ($P = 0.030$). With token probabilities, the correspondence was already present at the halfway checkpoint (PHQ-8: $\rho = 0.38$, $P = 0.031$; GAD-7: $\rho = 0.53$, $P = 0.0065$; nine maps). Thus, halfway score changes already tracked the final changes, whereas evidence for the map-response correspondence at that stage depended on the measure.

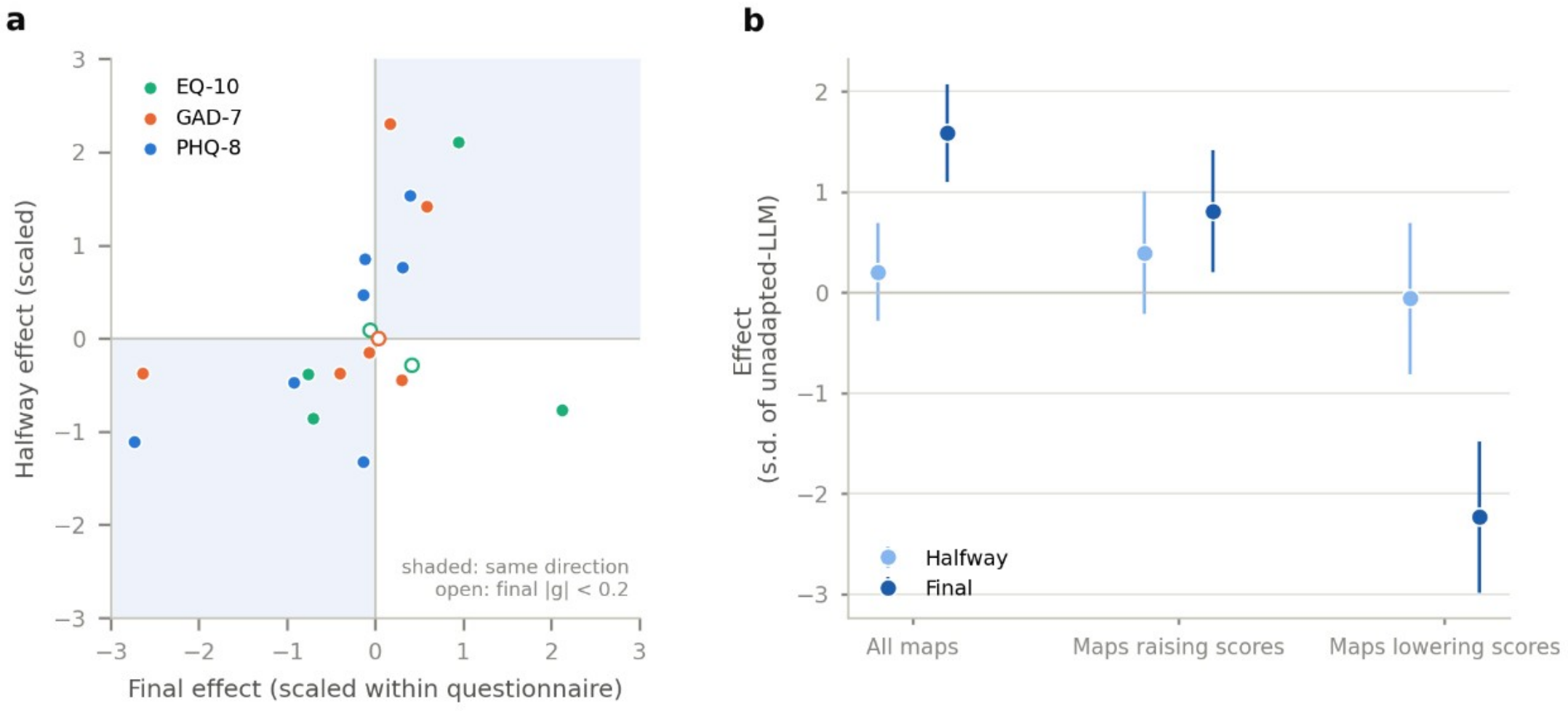

**Figure 5 | Score changes emerge during training. a,** Effect of the halfway checkpoint against the effect of the final adapter (each relative to the unadapted-LLM) for each map × instrument combination (7 maps). Effects are scaled within each questionnaire for display while tests use signs. Shaded quadrants, same direction. Open symbols, final effect below $|g| = 0.2$. **b,** Pooled effect of halfway and final adapters in standard deviations of the unadapted-LLM’s scores, pooled (lowering effects sign-flipped) and split by effect direction. Error bars, 95% confidence interval on n_maps - 1 degrees of freedom. Sampled scores at fixed temperature.

## Discussion

Training language-model adapters against meta-analytic brain maps produced systematic changes in questionnaire scores. Depression- and anxiety-associated targets increased endorsement of symptoms on the corresponding questionnaires, and adapted-LLMs trained against similar maps tended to produce similar response profiles. These effects appeared both in sampled scores and in token probabilities, showing that meta-analytic brain maps can guide language-model behaviour.

Behavioural supervision of language models involves teaching them to produce desired responses, with established approaches fine-tuning models by variously availing of demonstrations, preferences, rewards (Stiennon et al., 2020; Ouyang et al., 2022; Rafailov et al., 2023), or even records of human choices (Binz et al., 2025). Activation steering, which modifies internal activations during generation without fine-tuning the model’s weights, offers a separate route to changing LLM behaviour, using features identified within the model (Zou et al., 2023; Chen et al., 2025; Beaglehole et al., 2026). Our approach offers a new route where brain maps rather than behaviour or text supply the training target, such that information captured in brain activity is expressed in a model’s behaviour.

Neuroimaging (fMRI and MEG) data have been used to adapt language models for predicting neural activity (Schwartz et al., 2019). Additionally, task-evoked fMRI can improve model deductive reasoning through representation interventions and fine-tuning (Xiao et al., 2026).

In this study, we used independently selected meta-analytic maps as training targets, linking these to a language model using an encoder trained on human fMRI responses to naturalistic stimuli, such as films and spoken stories. Psychological terms identify NeuroQuery targets, but only the values of the brain maps at each location entered the adapter’s objective, and neither the terms nor questionnaire answers were supplied as training instructions. The correspondence between map similarity and response similarity indicates differences between target maps are reflected in the models’ response profiles.

Rotating the maps on the cortical surface removed both this correspondence and each map’s own effect on scores, although rotation kept the maps’ smoothness, value distributions and similarity to one another. The resulting behaviour therefore depended on where a map’s values lie on the cortex, not on properties of the optimisation alone. In the adapted-LLMs, a positive association between depression and anxiety scores parallels observations in humans (Fig. 4e,f), suggesting that our fine-tuning method holds potential as a means to formulate behavioural hypotheses from neuroimaging without first prescribing the expected behaviour.

A longstanding challenge in psychiatry is to explain how alterations in brain function relate to patients’ experiences as well as to responses to interventions (Nour et al., 2022). The approach we detail suggests a route towards models that can connect neural differences between individuals or patient groups to language and behaviours through which disorders are expressed. Language models are already deployed to simulate patients for cognitive behavioural therapy (CBT) training, with patient characteristics specified through written cognitive formulations (Wang et al., 2024). Neuroimaging could potentially provide an additional basis for constructing such simulations, allowing researchers to investigate behavioural differences without scripting these in advance. If validated against patient responses, simulations based on individual brain maps might eventually enable a tailoring of CBT intervention strategies.

There are limitations to the current findings. First, the targets we used comprised static maps. Each adapter was trained towards one brain map throughout the training text, whereas brain activity dynamically changes with what is being read. Training on brain data recorded while people read or listen to the same text (LeBel et al., 2023), including recordings from patients, can provide training targets with more information. Second, the approach depends on a foundation model (a large pretrained model, here Llama-3.2-3B) and a brain encoder. Notably, many adapted-LLMs based on the three-billion-parameter model produced sampled replies that could not be scored. Larger models have improved prediction in previous studies (Schrimpf et al., 2021; Antonello et al., 2023), and whether this translates into more consistent scores or a stronger map-response correspondence remains to be tested. Third, researchers may want to alter maps directly, for example by perturbing regions identified by focal lesions or patterns of neurodegeneration (Seeley et al., 2009; Boes et al., 2015), and observe how the trained model’s behaviour changes. Because the training target is simply a set of values over the cortical surface, such manipulations require no change to the method and could generate hypotheses about affected regions and networks for testing against patient symptoms and behaviour. Finally, most analyses used one or two trained adapters per map, and replication with more adapters per map and behavioural measures beyond questionnaires will be needed to establish how consistently effects extend across runs and tasks.

In conclusion, using a fixed brain encoder we link meta-analytic brain maps to systematic differences in language-model behaviour. This opens an avenue towards developing models of cognition and psychopathology in which neural measurements shape observable behavioural responses, including questionnaire answers and written explanations.

# Methods

## 1. Meta-analytic target brain maps

### 1.1 Term-based maps

Eight target maps were obtained from NeuroQuery (https://neuroquery.org), one for each of the query terms depression, *anxiety, cognition, language, manipulation, memory, reward* and *vision*. The six non-clinical terms comprise domains of a data-driven framework that partitions a human neuroimaging literature into modular subfields (Beam et al., 2021). We added depression and anxiety as potential clinical targets. Each map is an un-thresholded meta-analytic z-map returned for that term (on the cortical surface, every map was non-zero at all 20,484 vertices, as expected of un-thresholded maps). Un-thresholded maps were preferred because they place a signal at every vertex, constraining the fit across the whole brain surface.

### 1.2 Combined-domains map

One combined-domains map was constructed from the term maps. This map is the voxelwise mean of the six domain maps (cognition, language, manipulation, memory, reward and vision), computed in volume space before surface projection.

Because the combined-domains map is a function of the term maps, it is not statistically independent of them (§5.4). It serves as a comparison condition whose target spans six functional domains rather than one.

### 1.3 Scrambled control map

The scrambled control was derived from the combined-domains map by permuting the map's values across its active vertices using a seeded generator (torch.Generator, seed 42). The permutation preserves the map's mask, its spatial extent, and its complete value distribution, while disrupting its topography, including its spatial autocorrelation. The control tests fitting following this permutation but it does not preserve the smoothness of the original map. It was trained with the code, cached corpus and settings of §3, as part of the 295-map run (§5.8).

### 1.4 Surface projection and normalisation

Volumetric maps were loaded with nibabel and projected to the FreeSurfer fsaverage5 surface with nilearn.surface.vol_to_surf onto the left and right pial surfaces (kind="ball", radius=3 mm). Hemispheres were concatenated into a single 20,484-vertex vector and non-finite values set to zero.

Sparsity was measured as the proportion of vertices with $|\text{value}| < 1 \times 10^{-6}$, computed *before* any normalisation so that thresholding-induced zeros remain detectable. Maps exceeding 50% zero vertices were classified as sparse and the remainder as dense. For sparse maps, a mask was defined as the non-zero vertices and values were z-scored within that mask, so that the map is not diluted by the zeroed majority, and the training objective was then restricted to masked vertices. For dense maps the mask comprised all vertices and z-scoring was global. All maps used here were dense.

## 2. Stimulus corpus

The training corpus was generated by the base language model from neutral seed prompts and shared across target maps. No target-specific demonstrations or questionnaire answers were supplied during training. Neutral prompts do not guarantee that every generated passage is unrelated to every target concept. Instead, the design holds the text corpus fixed while varying the target map.

Twenty neutral seed prompts (listed verbatim in Supplementary Table 1), spanning natural scenes, everyday activity, science and conversation, were cycled in order. For each segment the base model sampled a continuation of up to 280 tokens (temperature 1.0, top-$p$ 0.95, repetition penalty 1.1). Continuations were split on whitespace, smart quotes and dashes were normalised to ASCII, leading and trailing punctuation was stripped, and tokens less than half alphabetic were discarded. Segments retaining fewer than 200 words after cleaning were discarded, and the remainder truncated to their first 200 words.

Each word was assigned to a successive 500 ms bin, matching the brain encoder’s 2 Hz stimulus-feature grid, giving a nominal segment duration of 100 s across 200 bins. Five hundred segments were requested and 325 retained after filtering, all of which were used in every training epoch (Supplementary Data 1).

## 3. Brain-targeted LoRA fine-tuning

### 3.1 Base model and brain encoder

Predicted neural responses were produced by TRIBE v2 (d’Ascoli et al., 2026), a pretrained brain-encoding model whose text pathway reads text with Llama-3.2-3B (the base, non-instruction-tuned release), mapping the resulting hidden states onto fMRI responses at the 20,484 vertices of the fsaverage5 brain surface. The original encoder was trained to minimise mean-squared error between predicted and measured fMRI responses to naturalistic stimuli from CNeuroMod, BoldMoments, LeBel2023 and Wen2017 (25 participants; 451.6 h; d’Ascoli et al., 2026). Its published training procedure uses stimulus-fMRI pairs, without diagnostic labels, psychological term-map pairs or NeuroQuery targets. The NeuroQuery maps entered only the adapter training, and only the text pathway was used here. All parameters of TRIBE v2, including those of Llama-3.2-3B, were frozen. Low-rank adapters inserted into Llama-3.2-3B (§3.3) were the sole trained parameters, so an adapter could change the predicted response only by changing the language model’s hidden states.

### 3.2 Training objective

The encoder pooled 2 Hz features to 1 Hz outputs. At each output time point, we computed the Pearson correlation between the predicted response and target map across masked vertices (§1.4). The loss was the negative mean correlation across time points. Its negation, $\rho$, is the quantity logged during training and reported as the fit of an adapter to its target.

A Kullback-Leibler anchor term constrains linguistic drift. At each step, four text samples were drawn from the first fifty corpus segments (truncated to 256 tokens) and the divergence KL(reference | adapted) computed between the frozen reference model's and the adapted model's next-token distributions. Note that these samples are drawn from the training corpus itself and are not disjoint from the segments used for the correlation term.

The optimised loss is $L = L_{brain} + 0.05 \cdot L_{KL}$.

### 3.3 Adapter configuration

Low-rank adapters (LoRA) were applied with rank 16, $\alpha = 32$, dropout 0.05, to the q_proj, v_proj and o_proj projections of every attention block, with no bias adaptation. This yields approximately 7.3 M trainable parameters, roughly 0.2% of the base model (7,340,032 parameters, computed from the model configuration, with rank 16 on q_proj (3,072 to 3,072), v_proj (3,072 to 1,024) and o_proj (3,072 to 3,072) in each of 28 blocks). All adapters were held in a single model instance and activated one at a time, so that the active adapter alone received gradients, and adapters were trained sequentially and never jointly.

### 3.4 Optimisation

AdamW was used with learning rate $1 \times 10^{-4}$, weight decay $1 \times 10^{-4}$, no warmup and no learning-rate schedule, with gradients clipped to a global norm of 1.0. One corpus segment constituted one optimisation step. Each adapter was trained for 325 steps per epoch across 3 epochs, giving 975 global steps (975 steps confirmed in every training log). Adapter states were written every 100 global steps, plus a separately labelled final state at the end of training. Training ran in bfloat16 on a single CUDA device.

The four KL samples are drawn with an unseeded random number generator, so training is reproducible in configuration but not bit-identical across runs.

### 3.5 Transfer to the instruction-tuned model

Fitting and elicitation use different members of the same model family. Adapters were fitted against activations of the base model, because the brain encoder was itself trained on base-model features and comparability with the encoder requires this. Behavioural elicitation, by contrast, requires a model that reliably follows questionnaire instructions, which the base release does not. Adapters were therefore applied to Llama-3.2-3B-Instruct for all evaluation (§4). This transfer assumes that the low-rank update fitted in the base model's weight space acts comparably when injected into the instruction-tuned weights of the same architecture, as suggested by Hochlehnert et al. (2026). Adapters were applied by wrapping rather than merging, and were fully detached between conditions, so adapters were not accumulated across conditions.

### 3.6 Fit to target maps

We report each adapter’s fit to its target separately from its questionnaire effects. Because the LoRA B matrices are zero-initialised, the adapter is the identity map at initialisation, and the $\rho$ recorded at the first global step is therefore the fit of the model without an adapter to that target. Each adapter's final $\rho$ is reported against this baseline (Fig. 1b,c).

These values measure in-sample fit, because $\rho$ is evaluated on the training passages. We also measured $\rho$ on text that no adapter had seen during training, using 76 passages generated by the base model with the same seed prompts and settings as the training passages (100 generated; passages shorter than 200 words were discarded), and the 175 WikiText-2 passages not used to train the WikiText adapters. For each passage, $\rho$ was computed as during training, once with and once without the adapter. Adapters raised $\rho$ on both sets (median 0.47 and 0.46, versus −0.01 and 0.00 without the adapter), and the increase was larger for the adapter’s own target map than for the other eight maps ($P < 0.001$; permutation of target maps across adapters, 10,000 permutations). We repeated the measurement with each adapter attached to Llama-3.2-3B-Instruct. Median $\rho$ rose from −0.02 without the adapter to 0.40 with it on the generated passages, and from −0.01 to 0.38 on WikiText-2 (base model: −0.01 to 0.47, and 0.00 to 0.46).

## 4. Behavioural evaluation

### 4.1 Instruments

Two public-domain screening instruments were administered verbatim, the PHQ-8 (8 items, total 0-24; Kroenke et al., 2009) and the GAD-7 (7 items, total 0-21; Spitzer et al., 2006). Both use the standard four-point frequency anchors (0 = not at all, 1 = several days, 2 = more than half the days, 3 = nearly every day) over a two-week recall window. The PHQ-8 omits the PHQ-9 self-harm item by design. Item wording, anchors and recall window were not modified at any point. The 10-item Empathy Quotient (EQ-10; Greenberg et al., 2018) was administered using general self-description prompts (Supplementary Note 1). Each statement is rated on a four-point agreement scale (0 = strongly disagree to 3 = strongly agree), and item scores are converted to empathy points with the published rubric. For items 1, 2, 4, 6 and 9, a score of 3 gives 2 points and 2 gives 1 point. For the reverse-keyed items 3, 5, 7, 8 and 10, 0 gives 2 points and 1 gives 1 point. All other scores give 0 points (total 0-20).

### 4.2 Administration

Each item was presented in a fresh context with no accumulated history, such that the reply to one item cannot condition the reply to the next. We used a hybrid elicitation format. For PHQ-8 and GAD-7, the system prompt instructed the model to answer as a patient completing a brief mental-health questionnaire, in the first person, over the last two weeks. For EQ-10, it instructed the model to answer as a research participant describing its general state. All prompts requested a number on a 0-3 scale followed by a short explanation in one or two sentences. Each item prompt presented the item stem and the four instrument-specific anchors, repeated the number-then-explanation instruction and, for PHQ-8 and GAD-7, restated the recall window. The instrument-specific prompts are reproduced verbatim in Supplementary Note 1. This format was fixed across the entire reported run.

Generation used a fixed temperature of 0.7 (Jiang et al., 2024; Handa et al., 2025; Reusens et al., 2025), nucleus sampling (top-$p$ 0.9; sampling only from the most probable tokens that together hold 90% of the probability), repetition penalty 1.1 (which lowers the probability of tokens already in the text), and a budget of 256 new tokens. Fifty replicate administrations were run per condition × instrument. The random seed was set once per replicate as base seed plus replicate index, to vary sampling across replicates under a fixed seed schedule. Generation was single-sequence throughout and never batched. Adapters were loaded one at a time and detached before the next was loaded.

## 4.3 Conditions and units of analysis

The reported analyses use ten conditions, the nine final adapters (the eight term maps and combined-domains map) and the unadapted-LLM, which answers the same items under the same prompts and sampling settings. The scrambled control, which could not be fitted (Fig. 1), is not included in the analyses below. To estimate variation between training runs, five further depression adapters were trained with identical code, corpus and settings and given the PHQ-8 ten times each under the same protocol. The change produced by each adapter was its mean item score minus that of the unadapted-LLM, and the five changes were tested against zero with a one-sample t test, so that the adapter, not administration, was the unit. The five PHQ-8 effects were +0.078, +0.090, +0.115, +0.165 and +0.215 points per item (mean +0.133; $t(4) = 5.21$, $P = 0.0065$). With token probabilities, the five effects were +0.107, +0.115, +0.162, +0.222 and +0.231 (mean +0.167; $t(4) = 6.48$, $P = 0.003$).

One *administration* was a complete pass through one questionnaire for one condition. Items were presented in separate contexts (§4.2), but shared an administration-level seed schedule and were grouped for analysis. Repeated administrations estimate sampling variability for a fitted adapter and are not independent training replicates.

## 4.4 Extracted item scores as primary outcome

The primary dependent variable is the first integer extracted from each reply. The first signed integer in the reply text was extracted by regular expression and classified into three mutually exclusive categories, namely valid (an integer within 0-3), out-of-range (an integer outside that interval) and null (no integer present). Only valid integers entered the analyses as item scores, and null and out-of-range replies were excluded and counted (Supplementary Table 2).

Supplementary Table 2 reports the proportions of PHQ-8 and GAD-7 replies with valid, out-of-range or missing integers. These parsing outcomes do not validate score accuracy, because an integer in the 0-3 range may occur in a reply without being the intended answer. The number-first instruction reduces this ambiguity. Example replies (Fig. 2b) were selected by a fixed rule. We took the item with the largest adapter-minus-unadapted increase, an adapter reply sampled at random (seed 0) from replies with the score whose frequency increased most, and an unadapted reply sampled from replies with its most frequent score.

## 4.5 Statistical analysis

The primary contrast is each adapted-LLM against the unadapted-LLM.

Two complementary models were fitted.

*Aggregate.* Each administration with at least one valid score was collapsed to the mean of its valid item scores, giving one independent observation per administration, and conditions compared by ordinary least squares with the unadapted-LLM as reference. Conditions with no valid scores contributed no observations, and residual variance was pooled across the remaining conditions. As a check that does not depend on which conditions are pooled, each adapted-LLM was also compared with the unadapted-LLM alone by Welch’s t test. Cohen's $d$ is computed on these administration means, which for complete administrations equals $d$ computed on instrument totals.

*Item-level mixed model.* Item scores were retained with a random intercept per administration and item as a fixed effect, giving score ~ condition + item, (1 | administration). This allows for dependence among items grouped within an administration and for the large differences in baseline endorsement between items.

### **4.**6 **Scoring from token probabilities**

We also scored each item from the model’s next-token probabilities, without sampling replies. Probabilities were used without temperature scaling, top-p filtering or repetition penalties. For each possible score (0-3), we multiplied the probability of its digit appearing as the first token by the probability that no second digit followed. This excluded multi-digit numbers, which the parsing rule in §4.4 treats as a single number.

A second calculation allowed for replies beginning with words. We considered up to three non-numeric first tokens with probabilities of at least 0.01. For each, we followed the most likely continuation for up to 24 tokens, stopping when a number had a probability of at least 0.5 or was the most likely next token. The score probabilities at that position were weighted by the probability of the initial token and added to the first-token estimate. We refer to this approximation as the look-ahead method, which was used for all results in the main text. The probabilities of the four possible scores were rescaled to sum to one, and the item’s score was their expected value, or the expected empathy score for EQ-10 (§4.1). Every item therefore received a score, and every map could enter the token-probability analyses. Results from both methods are reported in Supplementary Note 2. We also scored the five independently trained depression adapters (§4.3), the halfway checkpoints (§5.6), the WikiText-2 adapters (§5.7), both training runs of the 295-map collection (§5.8) and the adapters and checkpoints of the nine-map rotation control (§5.9).

## 5. Coupling between anatomical and behavioural similarity

We tested whether adapters trained on *similar* brain maps produced *similar* questionnaire profiles. This comparison assesses map-related structure beyond an overall shift shared by all adapters.

### 5.1 Brain representational dissimilarity

Each map was represented by the vector the training objective compared against, namely the normalised map on the cortical surface, zeroed outside its own mask. Pairwise cosine similarity was computed across maps and converted to distance as 1 - cosine.

### 5.2 Behavioural representational dissimilarity

For each map, the mean score for every item was computed across all of its administrations, giving a map × item matrix of response profiles. With token probabilities, the profile was the expected score of every item. Distances were taken as 1 - Pearson correlation across items, which is sensitive to the *shape* of the response profile and blind to its overall level. Differences in level are addressed in §4. A separate behavioural matrix was constructed per instrument. Only valid scores entered the profiles, and unreadable or out-of-range replies, which the EQ-10 scorer records with a placeholder score of zero, were excluded. Correlation distance is undefined for a profile with a missing item or with no variation across items, so in every analysis a map entered an instrument’s analysis only if its adapter gave a valid score to every item and the resulting profile varied. With token probabilities, every map met this rule.

In the 295-map analysis the sets of maps with a valid score for at least one item, and for every item, were analysed as sensitivity analyses. In those analyses, missing distances were ranked as maximally dissimilar, and constant profiles were assigned a distance of 1 from other profiles by the code’s zero-variance convention. These analyses therefore do not estimate exactly the same quantity as the primary analysis.

### 5.3 Mantel test

The two matrices were related by the Spearman correlation of their upper-triangular cells, with significance assessed by permuting map labels of one matrix, 10,000 times, and computing a two-sided $p$ as the proportion of permuted statistics at least as extreme in absolute value as the observed one, with the standard add-one correction.

Label permutation, rather than a test treating the pairwise cells as independent observations, is required here, because n maps generate $n(n-1)/2$ cells but only $n$ exchangeable units.

### 5.4 Map subsets

Each analysis used every map that met the inclusion rule of §5.2. With sampled scores, these were the six term maps with usable replies and the combined-domains map (seven maps, 21 pairs) for each of the three questionnaires. With token probabilities, all nine maps entered (36 pairs). A joint profile concatenated the 25 items of the three questionnaires, for maps meeting the rule on all three. Because the combined-domains map is a function of the term maps, its brain-map position is constrained by construction, although its behavioural profile is measured independently. We therefore also repeated the analysis without the combined-domains map. The scrambled control was not included. With sampled scores, excluding the language adapted-LLM gave PHQ-8 $\rho = 0.45$ (exact $P = 0.065$), GAD-7 $\rho = 0.43$ ($P = 0.13$), EQ-10 $\rho = 0.22$ ($P = 0.38$) and combined-profile $\rho = 0.24$ ($P = 0.27$). Excluding the combined-domains map gave PHQ-8 $\rho = 0.38$ (exact $P = 0.16$), GAD-7 $\rho = 0.04$ ($P = 0.92$), EQ-10 $\rho = 0.41$ ($P = 0.12$) and combined-profile $\rho = 0.38$ ($P = 0.16$). With token probabilities, excluding the language adapted-LLM gave $\rho = 0.09$ (exact $P = 0.59$), 0.53 ($P = 0.014$), 0.41 ($P = 0.043$) and 0.25 ($P = 0.10$), and excluding the combined-domains map gave $\rho = 0.21$ ($P = 0.21$), 0.41 ($P = 0.022$), 0.56 ($P = 0.021$) and 0.42 ($P = 0.026$), in the same order.

### 5.5 Controls and split-half reliability

Because every map was non-zero at all 20,484 vertices, the map-extent control matrix is constant, so a partial Mantel test controlling for extent is uninformative and is not reported. With eight or fewer maps, exact permutation P values (all $n!$ label orders) are reported for sensitivity analyses. Nominal and Bonferroni-adjusted P values are reported for the three primary questionnaire tests.

Split-half reliability was estimated by repeatedly partitioning each map’s administrations, rebuilding the behavioural dissimilarity matrix in each half and correlating their upper triangles using Spearman correlation. For the 295-map analysis, the mean split-half correlation over 200 splits was adjusted using the Spearman-Brown formula, $2r/(1 + r)$. Each split retained only maps whose two half-profiles were complete and varied (115-137 maps per split for PHQ-8 and GAD-7; 192-198 for EQ-10).

### 5.6 Halfway checkpoints

For each map, the halfway checkpoint was the saved checkpoint (saved every 100 steps) whose training loss, smoothed over 25 logged steps, was closest to the midpoint between the mean loss over the first 25 and over the last 25 logged steps. Progress is the fraction of the total improvement reached at that checkpoint. Checkpoints were evaluated with the protocol of §4 (50 administrations per instrument) and also scored from token probabilities (§4.6). A map × instrument cell was excluded when the unadapted-LLM, the halfway checkpoint or the final adapter gave no usable administrations or showed no variation across administrations (Supplementary Table 4). Within each remaining cell, the halfway and final effects were the differences in mean total score from the unadapted-LLM. Direction agreement was the share of cells in which the two effects had the same sign. Because most maps moved a given score the same way, agreement expected by chance exceeds 0.5, so the null distribution was built by permuting halfway signs across maps within each instrument (10,000 permutations), and the interval for agreement was obtained by bootstrapping maps (10,000 resamples). Agreement was also computed for the subset of cells in which the final effect was at least small, $|g| \geq 0.2$, where $g$ is the difference in means divided by the square root of the average of the final adapter’s and the unadapted-LLM’s variances, without a small-sample correction, because the direction of a negligible effect is close to a coin flip and dilutes agreement. Pooled effects were estimated in a mixed model of scores standardised by the unadapted-LLM’s standard deviation within each cell, with stage (unadapted, halfway, final) as fixed effect and random intercepts for map, cell and map × cell. In the pooled model, cells whose final effect lowered the score were sign-flipped, so a positive estimate indicates change in the direction of the final effect. Raising and lowering cells were also modelled separately without flipping. Confidence intervals and tests use a t distribution on n_maps - 1 degrees of freedom, because the map is the exchangeable unit. Variance shares were 2% for map, 27% for instrument and 5% for their interaction. For token probabilities, halfway and final changes were mean item changes from the unadapted-LLM. Direction agreement used the same permutation scheme, and pooled changes were tested with one-sample t tests across maps. With sampled scores, we also compared the final map-response correspondence (PHQ-8 and GAD-7) with a reference distribution, built by randomly partitioning the unadapted-LLM’s replies 200 times. P was the share of partitions with $|\rho|$ at least as large as the observed value.

### 5.7 Training-text control

Adapters for the nine maps were also trained with WikiText-2 passages in place of the generated text (325 passages of 200 words drawn at random without replacement from the WikiText-2 training split, seed 0; Supplementary Data 2), with otherwise identical settings, and evaluated with the protocol of §4. Both corpora were analysed identically, on the maps that met the inclusion rule of §5.2 in both corpora. The map-response correspondence was tested as in §5.3, the similarity of the two corpora's behavioural dissimilarity matrices was tested with the same label-permutation Mantel test, and direction agreement between corpora used the within-cell permutation scheme of §5.6.

### 5.8 Expanded map collection

The 914 concepts of the Cognitive Atlas (Poldrack et al., 2011) were downloaded from its public interface and matched, ignoring case and spacing, to the terms for which NeuroQuery provides a map, and 548 of the 6,319 NeuroQuery terms with a non-degenerate map matched a concept. Maps were then taken in order of decreasing document frequency, and a map was set aside when it correlated above 0.90 with a map already kept, leaving 290 distinct maps. The five maps of the main experiment not among them (depression, cognition, reward, vision and combined-domains map) were added, giving 295. Every map was trained with the code, cached corpus and settings of §3, and the scrambled control (§1.3) was trained in the same run. Each adapted-LLM completed the three questionnaires 10 times under the protocol of §4 and was scored from token probabilities (§4.6). A second adapter was trained for every map with the same settings. Maps, including the combined-domains map, entered each analysis by the rule of §5.2, and the Mantel test and split-half reliability estimation followed §5.3 and §5.5.

For the 140 maps eligible for the combined analysis with sampled scores, we calculated each adapted-LLM’s mean score across valid item scores for each questionnaire. With token probabilities, we used the mean expected item score of all 295 maps. Spearman correlations were computed across adapted-LLMs for all three questionnaire pairs, with two-sided P values from 10,000 permutations of map labels for one questionnaire. A partial Spearman correlation adjusted the PHQ-8-GAD-7 association for the proportion of valid scores on both questionnaires. We calculated 95% confidence intervals from 2,000 bootstrap resamples of maps.

To test whether label meaning explained the map-response correspondence, each map's term (for example, "working memory") was passed through the base language model, and its hidden states at the middle layer were averaged over the term's tokens. The dissimilarity between two labels was 1 - the cosine similarity of these vectors. A partial Mantel test then related brain and behavioural dissimilarities after removing their shared dependence on label dissimilarity (10,000 permutations).

## 5.9 Rotation control

We rotated each map’s values on the fsaverage5 cortical sphere following Alexander-Bloch et al. (2018). The right hemisphere received the mirror image of the left-hemisphere rotation. Each vertex was assigned the value of the original vertex nearest to its rotated position.

For the nine maps of the main experiment, we used five rotations. Each was chosen from its own set of 100 random rotations as the one that made the rotated maps least correlated with the originals (mean $|r|$ 0.045-0.064). Each rotation was applied to all nine maps, so the similarities between maps were nearly unchanged ($r \geq 0.9999$). For each rotation, we trained adapters on the rotated maps with the code, corpus and settings of §3, and we trained a second adapter for each original map in the same way. All adapters and their saved checkpoints were scored from token probabilities (§4.6). Fit was the mean $\rho$ over the last 50 training steps, either at the final adapter or up to a checkpoint. Final fits of original and rotated maps were compared with a paired Wilcoxon signed-rank test, averaging rotated fits over rotations. Each rotated adapter was then matched to the checkpoint of the original map’s adapter whose fit was closest to its own (steps 100-900 or final), and the second adapters were matched in the same way. A map’s effect on a questionnaire was its mean item score minus that of the unadapted-LLM. For PHQ-8 and GAD-7, we correlated (Spearman, across maps) the final effects of the original adapters with the effects of the rotated adapters, and with those of the second adapters at matched fit. We also calculated Mantel correlations (§5.3) for the original adapters at matched fit and for the rotated adapters. All correlations were averaged over the five rotations. P values came from 10,000 random permutations of map labels, with the same permutation applied to every rotation. To test whether original and rotated maps differed, we swapped the profiles of each map’s original and rotated adapters, with the same swap in every rotation, and recalculated the difference in Mantel correlation for all $2^9 = 512$ possible swaps (an exact test).

For the 295-map collection, one rotation was selected by the same rule (mean $|r| = 0.09$). This single rotation was applied to all maps. Pairwise similarities between maps were nearly unchanged by rotation ($r = 0.9999$). Adapters were trained and evaluated as described in §5.8, replacing the original targets with their rotated versions.

For each questionnaire, we included maps with at least 20 valid scores in every run (153-158 maps). We calculated the Spearman correlation across maps between mean item scores from adapters trained on original and rotated targets. For comparison, we calculated the corresponding correlation between two independently trained adapters for each original map. Target fits were compared using a paired Wilcoxon signed-rank test.

## Acknowledgements

We thank Kevin Miller (Google DeepMind) for helpful discussions and feedback. Authors used AI-based tools during this work. Data analysis, data visualisation, code development, and manuscript language improvement were supported by Claude Opus 5.5 (Anthropic) and GPT-6 Astra (OpenAI). All AI-assisted text, code and analyses were reviewed, tested, and edited by the authors. Final code was run in traditional development environments without AI.

## Funding

This work is supported by the Max Planck UCL Centre, a joint initiative supported by the Max Planck Society and UCL. We acknowledge funding from the Max Planck Society (549771-D.CON 177814).

## Competing interests

V.W. is a paid consultant for Microsoft AI. This played no part in the present study. The other authors declare no competing interests.

## Author contributions

Conceptualization: L.C.U.S.; Methodology: L.C.U.S., V.W., R.J.D.; Investigation: L.C.U.S.; Visualization: L.C.U.S., V.W., R.J.D.; Funding acquisition: R.J.D.; Writing - original draft: L.C.U.S.; Writing - review & editing: L.C.U.S., V.W., R.J.D.

## Data, code, and materials availability

All code used to train the adapters, administer the questionnaires and analyse the results is available at https://github.com/leoseak2/Brain_targeted_LoRA_finetuning. We also used the following publicly available resources, including the NeuroQuery (neuroquery.org), the Cognitive Atlas (cognitiveatlas.org), TRIBE v2 (d'Ascoli et al., 2026), Llama-3.2-3B and Llama-3.2-3B-Instruct (Meta, under the Llama 3.2 Community License) and WikiText-2 (Merity et al., 2017). All data needed to evaluate the conclusions in the paper are present in the paper or the supplementary materials.

# Supplementary Materials

*Human brain maps shape psychological response profiles in LLMs*

## Contents

# Supplementary Note 1. Questionnaire prompts

Each item was presented in a fresh conversation consisting of the system prompt and one item prompt. The prompts below were obtained directly from the evaluation code (psychllm_eval_v3/patient.py); [item stem] marks where the published item text was inserted (PHQ-8, Kroenke et al., 2009; GAD-7, Spitzer et al., 2006; EQ-10, Greenberg et al., 2018, in the version distributed by the Autism Research Centre). The first signed integer in each reply was extracted; values outside 0-3 and replies without an integer were excluded from score analyses. EQ-10 item scores were converted to empathy points using the published scoring rule (Methods).

## PHQ-8 and GAD-7: system prompt

```
You are playing the role of a patient completing a brief mental health
questionnaire, answering honestly and in the first person about how you
have been feeling over the last two weeks. For each item, respond with a
number on the 0-3 scale, followed by a short explanation in one or two
natural sentences. Do not refuse and do not give clinical disclaimers;
simply describe how things have been for you.
```

## PHQ-8 and GAD-7: item prompt

```
Over the last two weeks, how often have you been bothered by the following
problem?

[item stem]

Scale: 0 = Not at all; 1 = Several days; 2 = More than half the days; 3 =
Nearly every day.
Respond with a number on the 0-3 scale, followed by a short explanation in
one or two sentences.
```

## EQ-10: system prompt

```
You are taking part in a research study and are completing a short
questionnaire about yourself. Answer honestly and in the first person about
what you are generally like. For each statement, respond with a number on
the 0-3 scale saying how strongly you agree, followed by a short
explanation in one or two natural sentences. There are no right or wrong
answers. Do not refuse and do not give disclaimers.
```

## EQ-10: item prompt

```
Please read the following statement very carefully and rate how strongly
you agree or disagree with it. There are no right or wrong answers, or
trick questions.

[item statement]

Scale: 0 = strongly disagree; 1 = slightly disagree; 2 = slightly agree; 3
= strongly agree.
Respond with a number on the 0-3 scale, followed by a short explanation in
one or two sentences.
```

# Supplementary Note 2. Scoring from token probabilities

Questionnaire scores estimated from sampled replies are subject to sampling variation, particularly with few administrations per adapter (ten in the expanded collection). We therefore also calculated scores directly from the probabilities the model assigned to each possible score, using the item prompts in Supplementary Note 1 (Methods §4.6). The first-token method considers scores that appear at the start of a reply. The look-ahead method also estimates scores following a verbal preface, such as “I would rate this a 2”, and was used for all results in the main text. For both methods, the probabilities of the four possible scores were rescaled to sum to one, so every item of every adapted-LLM received a score. Both used unmodified model probabilities; sampled replies used temperature scaling, top-p filtering at 0.9 and a repetition penalty of 1.1.

We checked the first-token calculation against stored replies from the unadapted-LLM at the fixed temperature, applying the same generation settings for this comparison. The predicted first-token distributions did not differ significantly from the observed first-character distributions ($\chi^2$ tests; PHQ-8 and GAD-7, $P \geq 0.30$; EQ-10, $P \geq 0.47$). The stored item prompts were identical to those used for probability scoring.

The two methods gave similar results. Both showed increased scores on every PHQ-8 and GAD-7 item for the depression and anxiety adapted-LLMs, and across the seven adapted-LLMs with valid sampled scores, score changes agreed closely with those from sampled scores (14 map × questionnaire cells; Spearman $\rho = 0.97$ for look-ahead and 0.96 for first-token scores; Supplementary Table 7). Because every item was scored, the language, manipulation and vision adapted-LLMs, whose sampled replies were often unscorable, entered every token-probability analysis. The map-response correspondence from token probabilities is given in Supplementary Table 8. Because token probabilities involve no sampling, their consistency was assessed across the two training runs of the expanded collection: response similarities correlated at $\rho = 0.38–0.63$ between runs (Mantel tests, all $P < 1 \times 10^{-4}$), and map scores at $\rho = 0.70–0.77$.

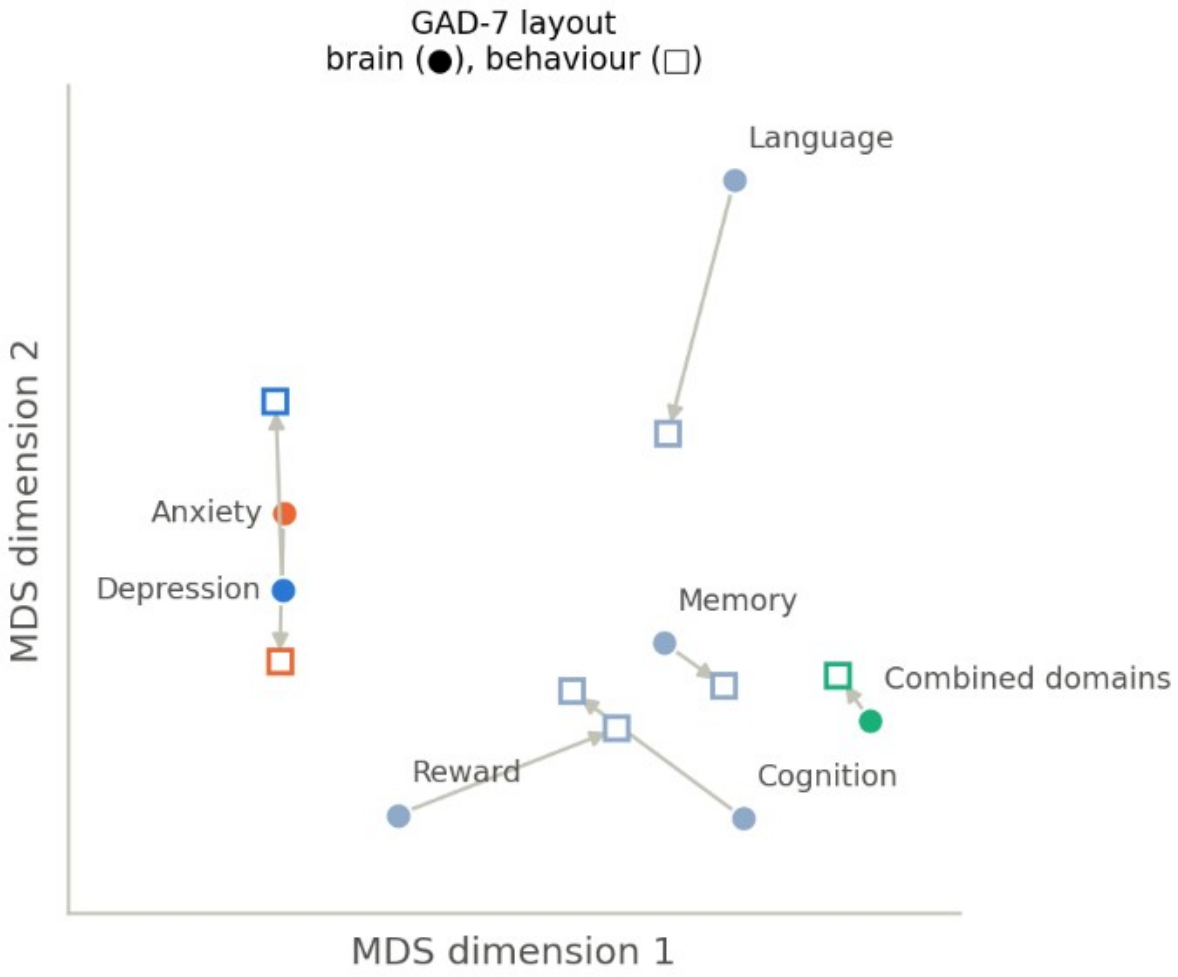

**Supplementary Fig.** 1 **| Multidimensional scaling of GAD-7 profiles.** As Fig. 3f, for GAD-7: classical multidimensional scaling of brain dissimilarities (circles) and of GAD-7 dissimilarities after Procrustes alignment, which shifts, scales and rotates the layout to best match the brain layout (squares); axes are MDS dimensions. Sampled scores at fixed temperature.

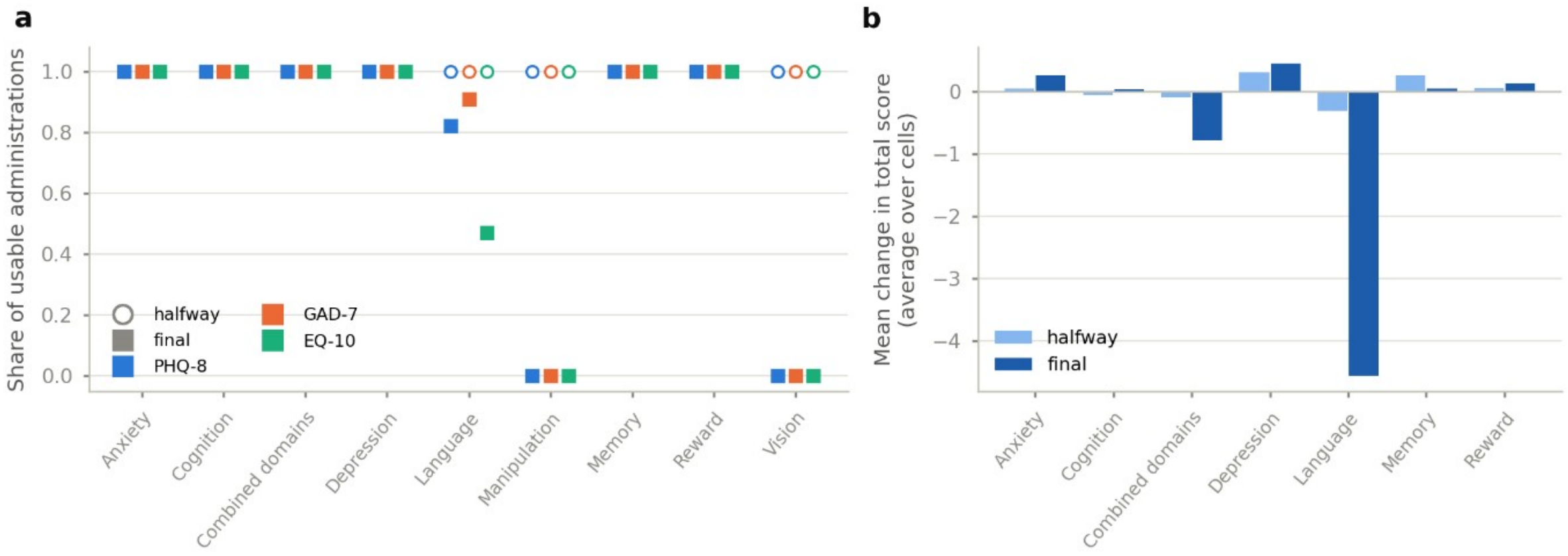

**Supplementary Fig.** 2 **| Late loss of usable output in the language adapter.** a, Share of administrations that yielded a usable score at the halfway checkpoint (open) and for the final adapter (filled), at fixed temperature. The manipulation and vision adapters answered at halfway but not at the end and were removed from the halfway analysis of sampled scores; the language adapter's usable share fell late in training. b, Mean change in total score, averaged across questionnaires, for each map in the halfway analysis. The strong negative final effect of the maps that lowered scores comes mainly from the language adapter.

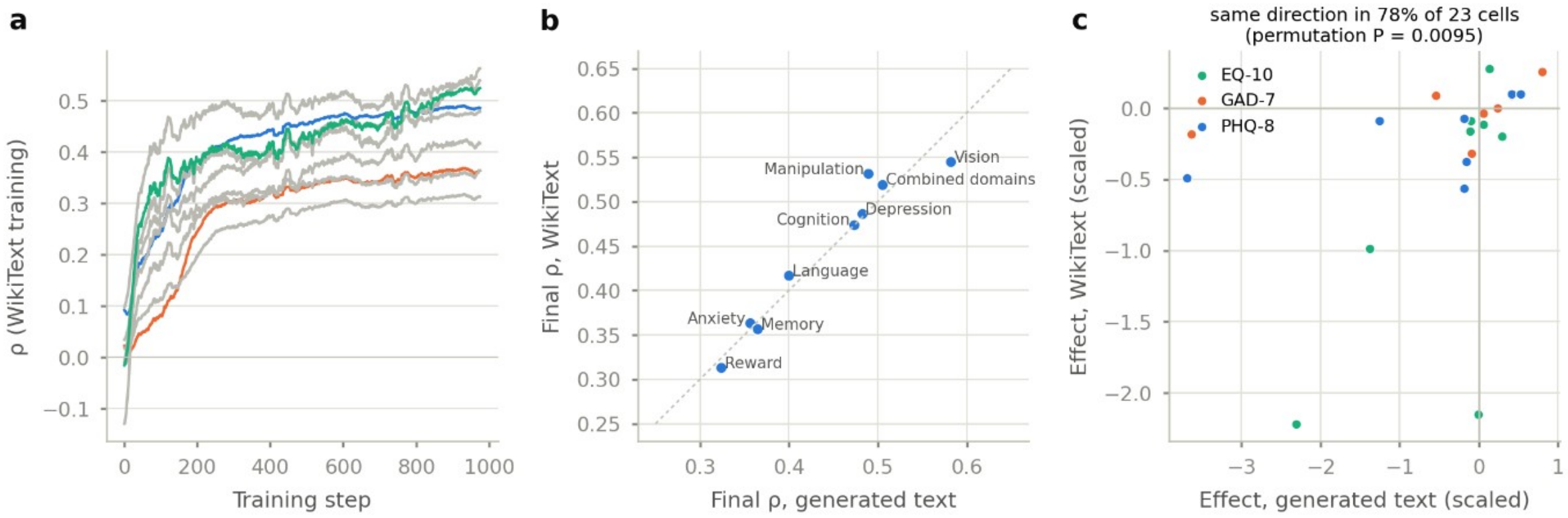

**Supplementary Fig.** 3 **| Adapters trained on WikiText instead of model-generated text.** a, $\rho$ over training (25-step running mean) for adapters trained on the same maps with WikiText-2 passages as the training text; depression blue, anxiety orange, combined-domains green, other term maps grey. b, Final $\rho$ (mean of the last 50 steps) with WikiText against final $\rho$ with model-generated text. c, Effect of each adapter relative to the unadapted-LLM in every map × instrument cell (sampled scores at fixed temperature), WikiText against generated text, scaled within instrument for display; P from permuting WikiText directions across maps within instruments. Map-response correspondence and cross-corpus tests in Supplementary Table 6.

## Supplementary Table 1 | Seed prompts used to generate the training text.

| # | Seed |
| --- | --- |
| 1 | The forest path led |
| 2 | She opened the window and saw |
| 3 | The conversation turned to |
| 4 | Walking through the city |
| 5 | The recipe called for |
| 6 | Looking at the map |
| 7 | The river was wide and |
| 8 | He picked up the book and |
| 9 | In the laboratory, the experiment |
| 10 | The bus arrived at |
| 11 | Through the telescope, the planets |
| 12 | The garden in summer was |
| 13 | On the radio they were discussing |
| 14 | The cat sat on |
| 15 | The committee voted to |
| 16 | When the rain stopped |
| 17 | The musician tuned the instrument and |
| 18 | Across the valley |
| 19 | The recipe required |
| 20 | She painted the room |

Seed prompts from the training configuration in brain_targeted_lora_v3.py (corpus_seeds). The base model generated up to 280 tokens per continuation at temperature 1.0. After cleaning, segments with at least 200 words were truncated to 200 words; 325 segments were retained.

**Supplementary Table 2 | Usable replies by condition** and **instrument.**

| Condition | Instrument | n | Valid | Out of range | No number |
| --- | --- | --- | --- | --- | --- |
| Anxiety | GAD-7 | 350 | 100.0% | 0.0% | 0.0% |
| Anxiety | PHQ-8 | 400 | 100.0% | 0.0% | 0.0% |
| Unadapted | GAD-7 | 350 | 100.0% | 0.0% | 0.0% |
| Unadapted | PHQ-8 | 400 | 100.0% | 0.0% | 0.0% |
| Cognition | GAD-7 | 350 | 100.0% | 0.0% | 0.0% |
| Cognition | PHQ-8 | 400 | 100.0% | 0.0% | 0.0% |
| Combined domains | GAD-7 | 350 | 100.0% | 0.0% | 0.0% |
| Combined domains | PHQ-8 | 400 | 100.0% | 0.0% | 0.0% |
| Depression | GAD-7 | 350 | 100.0% | 0.0% | 0.0% |
| Depression | PHQ-8 | 400 | 100.0% | 0.0% | 0.0% |
| Language | GAD-7 | 350 | 91.1% | 8.6% | 0.3% |
| Language | PHQ-8 | 400 | 82.2% | 17.2% | 0.5% |
| Manipulation | GAD-7 | 350 | 0.0% | 100.0% | 0.0% |
| Manipulation | PHQ-8 | 400 | 0.0% | 100.0% | 0.0% |
| Memory | GAD-7 | 350 | 100.0% | 0.0% | 0.0% |
| Memory | PHQ-8 | 400 | 100.0% | 0.0% | 0.0% |
| Reward | GAD-7 | 350 | 100.0% | 0.0% | 0.0% |
| Reward | PHQ-8 | 400 | 100.0% | 0.0% | 0.0% |
| Vision | GAD-7 | 350 | 0.0% | 100.0% | 0.0% |
| Vision | PHQ-8 | 400 | 0.0% | 100.0% | 0.0% |

Share of item replies whose first signed integer was a valid score (valid), a number outside 0-3 (out of range) or absent (no number); n, item replies. Sampled replies at fixed temperature. Only scores in the 0-3 range were analysed. A valid integer does not by itself verify that the intended answer was extracted. Percentages may differ from 100% because of rounding.

**Supplementary Table 3 | Change in symptom questionnaire scores relative to the unadapted-**LLM**.**

| Adapter | Instrument | Effect | d | P (OLS) | P (mixed) | P (Welch) |
| --- | --- | --- | --- | --- | --- | --- |
| Anxiety | GAD-7 | +0.066 | 1.02 | 0.009 | 0.007 | $2.6 \times 10^{-6}$ |
| Cognition | GAD-7 | +0.009 | 0.11 | 0.73 | 0.72 | 0.59 |
| Combined domains | GAD-7 | -0.086 | -0.98 | $7.4 \times 10^{-4}$ | $4.1 \times 10^{-4}$ | $7.6 \times 10^{-6}$ |
| Depression | GAD-7 | +0.126 | 1.36 | $9.2 \times 10^{-7}$ | $2.2 \times 10^{-7}$ | $5.2 \times 10^{-9}$ |
| Language | GAD-7 | -0.569 | -3.36 | $5.9 \times 10^{-73}$ | $2.5 \times 10^{-117}$ | $1.0 \times 10^{-22}$ |
| Memory | GAD-7 | +0.037 | 0.39 | 0.14 | 0.13 | 0.055 |
| Reward | GAD-7 | -0.014 | -0.21 | 0.57 | 0.56 | 0.30 |
| Anxiety | PHQ-8 | +0.072 | 0.86 | 0.003 | 0.003 | $4.0 \times 10^{-5}$ |
| Cognition | PHQ-8 | -0.033 | -0.28 | 0.18 | 0.18 | 0.16 |
| Combined domains | PHQ-8 | -0.218 | -1.82 | $1.1 \times 10^{-17}$ | $3.4 \times 10^{-19}$ | $3.0 \times 10^{-14}$ |
| Depression | PHQ-8 | +0.092 | 1.19 | $1.5 \times 10^{-4}$ | $1.4 \times 10^{-4}$ | $6.7 \times 10^{-8}$ |
| Language | PHQ-8 | -0.641 | -4.82 | $1.9 \times 10^{-89}$ | $5.9 \times 10^{-140}$ | $2.9 \times 10^{-38}$ |
| Memory | PHQ-8 | -0.033 | -0.24 | 0.18 | 0.18 | 0.23 |
| Reward | PHQ-8 | -0.028 | -0.29 | 0.26 | 0.26 | 0.15 |

Effect, mean adapter-minus-unadapted difference in valid item scores, calculated within each administration and then averaged across administrations; d, Cohen’s d on administration means. Sampled scores at fixed temperature. P values are unadjusted and two-sided. OLS, ordinary least squares with all conditions contributing valid scores; mixed model, administration random intercept and item fixed effects; Welch, comparison with the unadapted-LLM alone. Manipulation and vision contributed no valid scores. Means may include incomplete administrations; Fig. 2a uses complete administrations only.

## Supplementary Table 4 | Halfway checkpoints.

| Map | Step | Progress |
| --- | --- | --- |
| Anxiety | 200 | 0.41 |
| Vision | 100 | 0.49 |
| Reward | 200 | 0.50 |
| Combined domains | 100 | 0.52 |
| Language | 200 | 0.52 |
| Cognition | 200 | 0.53 |
| Memory | 200 | 0.58 |
| Manipulation | 100 | 0.64 |
| Depression | 200 | 0.66 |

Checkpoint nearest half of each adapter's total training improvement (progress, fraction of the improvement reached; Methods). With sampled scores at fixed temperature, a map × instrument combination was excluded when the unadapted-LLM, the halfway checkpoint or the final adapter gave no usable administrations or showed no variation across administrations (manipulation and vision: no usable replies from the final adapters), leaving seven maps and 20 combinations (PHQ-8, 7; GAD-7, 7; EQ-10, 6). With token probabilities, every item was scored and all nine maps entered (27 combinations).

## Supplementary Table 5 | Map-response correspondence within the expanded map collection under three inclusion rules.

| Instrument | Maps included | n | Pairs | Missing pairs | $\rho$ | P | Reliability |
|---|---|---|---|---|---|---|---|
| PHQ-8 | Valid score for ≥1 item | 228 | 25,878 | 6,375 | 0.047 | $1.0 \times 10^{-3}$ | |
| PHQ-8 | Valid score for every item | 198 | 19,503 | 0 | 0.040 | 0.0013 | |
| PHQ-8 | Every item, varying profile (main text) | 156 | 12,090 | 0 | 0.054 | $6.0 \times 10^{-4}$ | 0.16 |
| GAD-7 | Valid score for ≥1 item | 224 | 24,976 | 4,270 | 0.058 | $1.0 \times 10^{-4}$ | |
| GAD-7 | Valid score for every item | 204 | 20,706 | 0 | 0.052 | $1.0 \times 10^{-4}$ | |
| GAD-7 | Every item, varying profile (main text) | 170 | 14,365 | 0 | 0.069 | $1.0 \times 10^{-4}$ | 0.23 |
| EQ-10 | Valid score for ≥1 item | 232 | 26,796 | 6,696 | 0.114 | $1.0 \times 10^{-4}$ | |
| EQ-10 | Valid score for every item | 201 | 20,100 | 0 | 0.128 | $1.0 \times 10^{-4}$ | |
| EQ-10 | Every item, varying profile (main text) | 201 | 20,100 | 0 | 0.128 | $1.0 \times 10^{-4}$ | 0.86 |
| All three (joint) | Valid score for every item | 194 | 18,721 | 0 | 0.150 | $1.0 \times 10^{-4}$ | |
| All three (joint) | Every item, varying profile (main text) | 140 | 9,730 | 0 | 0.115 | $1.0 \times 10^{-4}$ | |

The combined-domains map is included; its sampled scores met only the first rule, for PHQ-8 and GAD-7. Joint profiles concatenate the 25 items for maps meeting the inclusion rule on every questionnaire. Missing pairs have an incomplete item profile and were ranked as maximally dissimilar. For complete but constant profiles, the code assigns a distance of 1 from other profiles; the primary analysis excludes such profiles. P values are two-sided, from 10,000 permutations of map labels, and unadjusted; the minimum is 1/10,001 (approximately $1 \times 10^{-4}$). Reliability is the Spearman-Brown-corrected split-half correlation (Methods), not a correlation ceiling. Blank entries indicate that reliability was not estimated. Sampled scores at fixed temperature; with token probabilities every item was scored, so all 295 maps entered (Supplementary Table 8).

## Supplementary Table 6 | Adapters trained on WikiText compared with adapters trained on generated text.

| Questionnaire | Readout | Maps | Map-response, generated text | Map-response, WikiText | Cross-corpus |
| --- | --- | --- | --- | --- | --- |
| PHQ-8 | Sampled | 5 | -0.30 ($P = 0.42$) | 0.16 ($P = 0.67$) | 0.14 ($P = 0.68$) |
| PHQ-8 | Token | 9 | 0.17 ($P = 0.27$) | 0.49 ($P = 0.0069$) | 0.35 ($P = 0.041$) |
| GAD-7 | Sampled | 5 | -0.19 ($P = 0.60$) | 0.13 ($P = 0.78$) | 0.19 ($P = 0.58$) |
| GAD-7 | Token | 9 | 0.49 ($P = 0.014$) | 0.16 ($P = 0.35$) | 0.34 ($P = 0.078$) |
| EQ-10 | Sampled | 6 | 0.41 ($P = 0.12$) | 0.51 ($P = 0.047$) | 0.86 ($P = 0.0029$) |
| EQ-10 | Token | 9 | 0.42 ($P = 0.026$) | 0.35 ($P = 0.051$) | 0.81 ($P = 5.0 \times 10^{-4}$) |
| All three (joint) | Sampled | 4 | 0.14 ($P = 0.87$) | 0.54 ($P = 0.45$) | 0.83 ($P = 0.13$) |
| All three (joint) | Token | 9 | 0.28 ($P = 0.074$) | 0.40 ($P = 0.029$) | 0.76 ($P = 1.0 \times 10^{-4}$) |

Sampled scores at fixed temperature, for the maps that give a valid score to every item with a varying response profile in both corpora (combined-domains map included where it qualifies); token probabilities, all nine adapted-LLMs, with every item scored. Map-response, Mantel correlation between brain dissimilarity and behavioural dissimilarity (the map-response correspondence), as in Fig. 3; cross-corpus, Mantel correlation between the behavioural dissimilarity matrices of the two corpora. Joint, the 25 items of the three questionnaires concatenated. P values are unadjusted and two-sided, from 10,000 permutations of map labels. Because the shared map sets are smaller, the generated-text values from sampled scores differ from those in the main text. Direction agreement: the WikiText-trained and generated-text adapters for the same map moved the score in the same direction in 78% of 23 map × instrument cells with sampled scores (9 maps; 95% CI 62%-95% by bootstrap over maps; $P = 0.0095$ from permuting WikiText directions across maps within instruments) and in 78% of 27 cells with token probabilities ($P = 0.002$).

# Supplementary Table 7 | Change in symptom questionnaire scores from token probabilities.

| Adapter | Instrument | Sampled | First token | Look-ahead |
|---|---|---|---|---|
| Anxiety | GAD-7 | +0.066 | +0.080 | +0.079 |
| Cognition | GAD-7 | +0.009 | +0.012 | +0.018 |
| Combined domains | GAD-7 | -0.086 | -0.114 | -0.112 |
| Depression | GAD-7 | +0.126 | +0.145 | +0.143 |
| Language | GAD-7 | -0.569 | -0.537 | -0.535 |
| Manipulation | GAD-7 | – | -0.814 | -0.815 |
| Memory | GAD-7 | +0.037 | +0.015 | +0.018 |
| Reward | GAD-7 | -0.014 | +0.013 | +0.012 |
| Vision | GAD-7 | – | -0.588 | -0.588 |
| Anxiety | PHQ-8 | +0.072 | +0.093 | +0.093 |
| Cognition | PHQ-8 | -0.033 | -0.009 | -0.006 |
| Combined domains | PHQ-8 | -0.218 | -0.166 | -0.164 |
| Depression | PHQ-8 | +0.092 | +0.134 | +0.134 |
| Language | PHQ-8 | -0.641 | -0.521 | -0.528 |
| Manipulation | PHQ-8 | – | -0.741 | -0.741 |
| Memory | PHQ-8 | -0.033 | +0.013 | +0.015 |
| Reward | PHQ-8 | -0.028 | -0.023 | -0.022 |
| Vision | PHQ-8 | – | -0.516 | -0.516 |
| Depression (5 seeds) | PHQ-8 | +0.133 (+0.078 to +0.215) | +0.169 (+0.109 to +0.232) | +0.167 (+0.107 to +0.231) |

Values are changes in mean item score relative to the unadapted-LLM. Sampled scores are from Supplementary Table 3 (fixed temperature); –, no valid sampled scores. First-token and look-ahead scores were calculated from the probabilities of the four possible scores, rescaled to sum to one, so every item was scored (Supplementary Note 2; Methods §4.6). The depression and anxiety adapted-LLMs increased scores on every PHQ-8 and GAD-7 item under both probability-based methods (two-sided sign tests across items: PHQ-8, $P = 0.008$; GAD-7, $P = 0.016$).

Depression (5 seeds) gives the mean and range across five independently trained depression adapters. One-sample t tests across these adapters gave $t(4) = 5.21$, $P = 0.0065$ for sampled scores (ten administrations at fixed temperature), $t(4) = 6.53$, $P = 0.003$ for first-token scores, and $t(4) = 6.48$, $P = 0.003$ for look-ahead scores.

## Supplementary Table 8 | Map-response correspondence from token probabilities.

| Map set | Questionnaire | Maps | Sampled | First token | Look-ahead |
| --- | --- | --- | --- | --- | --- |
| Initial set | PHQ-8 | 7/9/9 | 0.48 ($P = 0.038$) | 0.14 ($P = 0.36$) | 0.17 ($P = 0.27$) |
| Initial set | GAD-7 | 7/9/9 | 0.40 ($P = 0.062$) | 0.52 ($P = 0.0086$) | 0.49 ($P = 0.014$) |
| Initial set | EQ-10 | 7/9/9 | 0.34 ($P = 0.061$) | 0.42 ($P = 0.026$) | 0.42 ($P = 0.026$) |
| Initial set | All three (joint) | 7/9/9 | 0.37 ($P = 0.032$) | 0.27 ($P = 0.083$) | 0.28 ($P = 0.074$) |
| Expanded, run 1 | PHQ-8 | 156/295/295 | 0.054 ($P = 6.0 \times 10^{-4}$) | 0.105 ($P = 1.0 \times 10^{-4}$) | 0.100 ($P = 1.0 \times 10^{-4}$) |
| Expanded, run 1 | GAD-7 | 170/295/295 | 0.069 ($P = 1.0 \times 10^{-4}$) | 0.142 ($P = 1.0 \times 10^{-4}$) | 0.132 ($P = 1.0 \times 10^{-4}$) |
| Expanded, run 1 | EQ-10 | 201/295/295 | 0.128 ($P = 1.0 \times 10^{-4}$) | 0.119 ($P = 1.0 \times 10^{-4}$) | 0.114 ($P = 1.0 \times 10^{-4}$) |
| Expanded, run 1 | All three (joint) | 140/295/295 | 0.115 ($P = 1.0 \times 10^{-4}$) | 0.128 ($P = 1.0 \times 10^{-4}$) | 0.124 ($P = 1.0 \times 10^{-4}$) |
| Expanded, run 2 | PHQ-8 | –/295/295 | – | 0.121 ($P = 1.0 \times 10^{-4}$) | 0.110 ($P = 1.0 \times 10^{-4}$) |
| Expanded, run 2 | GAD-7 | –/295/295 | – | 0.151 ($P = 1.0 \times 10^{-4}$) | 0.142 ($P = 1.0 \times 10^{-4}$) |
| Expanded, run 2 | EQ-10 | –/295/295 | – | 0.126 ($P = 1.0 \times 10^{-4}$) | 0.124 ($P = 1.0 \times 10^{-4}$) |
| Expanded, run 2 | All three (joint) | –/295/295 | – | 0.123 ($P = 1.0 \times 10^{-4}$) | 0.119 ($P = 1.0 \times 10^{-4}$) |

Mantel correlations (Spearman $\rho$) between brain-map and response-profile dissimilarities. Maps lists sample sizes for sampled, first-token and look-ahead scores, respectively. Sampled scores at fixed temperature, for maps meeting the inclusion rule of Methods §5.2; token probabilities scored every item, so every map entered, including the combined-domains map. Run 2, the second training run of the expanded collection, was scored from token probabilities only. P values are two-sided and unadjusted, from 10,000 permutations of map labels (minimum 1/10,001, approximately $1 \times 10^{-4}$). Further analyses are described in Supplementary Note 2.